\documentclass[%
 reprint,
 superscriptaddress,
 amsmath,amssymb,
 aps,
 prl,
 nobibnotes,
 longbibliography,
 floatfix,
]{revtex4-2}
\usepackage{graphicx}
\usepackage[hidelinks]{hyperref}

\newcommand{\snv}{\mbox{$^{117}$SnV}}
\newcommand{\sn}{\mbox{$^{117}$Sn}}
\newcommand{\cthirteen}{\mbox{$^{13}$C}}
\newcommand{\ket}[1]{\ensuremath{|#1\rangle}}
\newcommand{\kb}[2]{\ensuremath{|#1_\mathrm{P},#2_\mathrm{M}\rangle}}
\newcommand{\kP}[1]{\ensuremath{|#1_\mathrm{P}\rangle}}
\newcommand{\dfdb}{\ensuremath{|df/dB|}}
\newcommand{\us}{~\textmu s}

\makeatletter
\newif\if@mainrefs \@mainrefstrue
\let\smrefs@list\@empty
\def\citation#1{\@for\refs@key:=#1\do{\if@mainrefs
  \global\expandafter\let\csname mainref@\refs@key\endcsname\@empty
 \else\@ifundefined{smref@\refs@key}{\global\expandafter\let\csname smref@\refs@key\endcsname\@empty
  \xdef\smrefs@list{\unexpanded\expandafter{\smrefs@list}\noexpand\refs@do{\refs@key}}}{}\fi}}
\def\mainrefs@end{\global\@mainrefsfalse}
\AtBeginDocument{\let\refs@bibitem\bibitem\let\citation\@gobble}
\long\def\refs@skip#1\BibitemShut#2{}
\def\refs@main[#1]#2{\@ifundefined{mainref@#2}{\refs@skip}{\refs@bibitem[{#1}]{#2}}}
\def\refs@supp[#1]#2{\begingroup\catcode`\#=12 \refs@grab{#1}{#2}}
\long\def\refs@grab#1#2#3\BibitemShut#4{\endgroup
 \@ifundefined{refs@t@#2}{\expandafter\newtoks\csname refs@t@#2\endcsname}{}%
 \global\csname refs@t@#2\endcsname{\refs@bibitem[{#1}]{#2@SM}#3\BibitemShut{#4}}}
\def\refs@do#1{\@ifundefined{refs@t@#1}{}{\the\csname refs@t@#1\endcsname}}
\newcommand\mainreferences{\def\bibitem{\@ifnextchar[{\refs@main}{\refs@main[]}}}
\newcommand\supplementcitations{\def\@extra@b@citeb{@SM}\if@filesw
 \immediate\write\@auxout{\string\providecommand\string\mainrefs@end{}\string\mainrefs@end}\fi}
\newcommand\supplementreferences{\begingroup\let\@extra@b@citeb\@empty\let\@FMN@list\@empty\let\label\@gobble
 \def\bibitem{\@ifnextchar[{\refs@supp}{\refs@supp[]}}\let\refs@endbib\endthebibliography
 \def\endthebibliography{\smrefs@list\refs@endbib}\@input{\jobname.bbl}\endgroup}
\makeatother

\begin{document}

\title{A fast and robust diamond quantum register enabled by clock transitions}

\author{Yuyang Han}
\email[Corresponding author: ]{asherhan@mit.edu}
\affiliation{Department of Electrical Engineering and Computer Science, Massachusetts Institute of Technology, Cambridge, MA 02139, USA}
\affiliation{Research Laboratory of Electronics, Massachusetts Institute of Technology, Cambridge, MA 02139, USA}
\author{Isaac B. W. Harris}
\affiliation{Department of Electrical Engineering and Computer Science, Massachusetts Institute of Technology, Cambridge, MA 02139, USA}
\affiliation{Research Laboratory of Electronics, Massachusetts Institute of Technology, Cambridge, MA 02139, USA}
\author{Chao Li}
\affiliation{Research Laboratory of Electronics, Massachusetts Institute of Technology, Cambridge, MA 02139, USA}
\author{Hanfeng Wang}
\affiliation{Department of Electrical Engineering and Computer Science, Massachusetts Institute of Technology, Cambridge, MA 02139, USA}
\affiliation{Research Laboratory of Electronics, Massachusetts Institute of Technology, Cambridge, MA 02139, USA}
\author{Helaman R. Flores}
\affiliation{Department of Electrical Engineering and Computer Science, Massachusetts Institute of Technology, Cambridge, MA 02139, USA}
\affiliation{Research Laboratory of Electronics, Massachusetts Institute of Technology, Cambridge, MA 02139, USA}
\author{Jinchen Wang}
\affiliation{Department of Electrical Engineering and Computer Science, Massachusetts Institute of Technology, Cambridge, MA 02139, USA}
\affiliation{Research Laboratory of Electronics, Massachusetts Institute of Technology, Cambridge, MA 02139, USA}
\author{Bejoy Sikder}
\affiliation{Department of Electrical Engineering and Computer Science, Massachusetts Institute of Technology, Cambridge, MA 02139, USA}
\affiliation{Research Laboratory of Electronics, Massachusetts Institute of Technology, Cambridge, MA 02139, USA}
\author{Sofia M. Patom\"aki}
\affiliation{Research Laboratory of Electronics, Massachusetts Institute of Technology, Cambridge, MA 02139, USA}
\author{Mingran Jia}
\affiliation{Department of Electrical Engineering and Computer Science, Massachusetts Institute of Technology, Cambridge, MA 02139, USA}
\affiliation{Research Laboratory of Electronics, Massachusetts Institute of Technology, Cambridge, MA 02139, USA}
\author{Genevieve Clark}
\affiliation{The MITRE Corporation, Bedford, MA 01730, USA}
\author{Erin Morissette}
\affiliation{The MITRE Corporation, Bedford, MA 01730, USA}
\author{Gerald Gilbert}
\affiliation{The MITRE Corporation, Bedford, MA 01730, USA}
\author{Matthew E. Trusheim}
\affiliation{Research Laboratory of Electronics, Massachusetts Institute of Technology, Cambridge, MA 02139, USA}
\affiliation{U.S. Army DEVCOM Army Research Laboratory, Adelphi, MD 20783, USA}
\author{Dirk R. Englund}
\email[Corresponding author: ]{englund@mit.edu}
\affiliation{Department of Electrical Engineering and Computer Science, Massachusetts Institute of Technology, Cambridge, MA 02139, USA}
\affiliation{Research Laboratory of Electronics, Massachusetts Institute of Technology, Cambridge, MA 02139, USA}

\begin{abstract}
Quantum information processing requires multi-qubit registers that combine long-lived memories with high-speed control.  Diamond color centers have emerged as leading quantum-register candidates, owing to their long-lived nuclear-spin memories and efficient spin-photon interfaces. However, the small magnetic moments that protect these memories make them slow to control, exemplifying a common dilemma in quantum platforms. Here, we show that clock transitions of a tin-117-vacancy center in diamond enable a fast and robust two-qubit register that resolves this dilemma. Since these transitions are first-order insensitive to magnetic-field noise while retaining an electron-spin transition moment, we achieve a memory coherence time of 0.16 seconds and demonstrate quantum-state transfer and entanglement within half a microsecond. Our results establish this register as a key building block for future quantum technologies.
\end{abstract}

\maketitle

\begin{figure*}[t]
\centering
\includegraphics{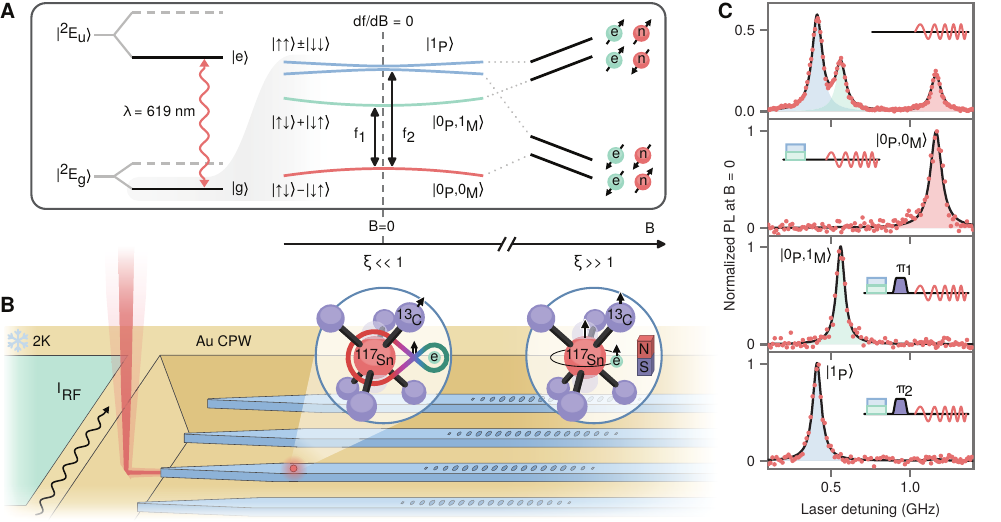}
\caption{\textbf{A clock-transition two-qubit register with a $^{117}$SnV center.} (A) Level structure. Left: the 619-nm optical transition between the lower spin--orbit branches $|g\rangle$ and $|e\rangle$ (solid lines) of the ground ($^2E_g$) and excited ($^2E_u$) states. Right: the four levels of $|g\rangle$ versus the field parameter $\xi$ [Eq.~(\ref{eq:xi})]. At zero field (dashed line; $\xi \ll 1$), they form the processing (P) and memory (M) qubit states, connected by the RF clock transitions $f_1$ and $f_2$; for $\xi \gg 1$, they become electron (e)--nuclear (n) product states. (B) Device: a $^{117}$SnV center (red dot) in a diamond waveguide on a gold-coated silicon light coupler; the gold layer also forms a shorted coplanar waveguide (CPW) to deliver the RF field. Atomic-structure schematics: a $^{117}$SnV center at $\xi \ll 1$ (left) and at $\xi \gg 1$ (right). (C) Chirped optical resonance excitation (CORE) spectra without state preparation (top) and after preparing \kb{0}{0}, \kb{0}{1}, and \kP{1}. Insets, pulse sequences (boxes, optical pumping on the same-color lines; $\pi_{1,2}$, RF $\pi$ pulses at $f_{1,2}$; wavy line, CORE readout). Dots, data; lines, Lorentzian fits; shading, each level's fitted line, colored as in (A).}
\label{fig:1}
\end{figure*}

\section{Introduction}
Quantum information processing promises unprecedented technologies in computing~\cite{Ladd2010quantum,Main2025distributed}, networking~\cite{Kimble2008quantum,Wehner2018quantum}, and sensing~\cite{Degen2017quantum,Stas2026entanglement}. Realizing these promises requires quantum registers whose coherence time is much longer than their gate duration~\cite{DiVincenzo2000physical}, because the number of gates that fit within their coherence time limits how many operations they can perform~\cite{Jiang2007distributed}. A register can stay coherent when it is isolated from its environmental errors, but high-speed operation requires such isolation to be partially opened for external control pulses. Therefore, long coherence times and fast gates are hard to achieve simultaneously, a challenge known as the protection--operation dilemma~\cite{Silveri2022many}, which arises generally in quantum platforms~\cite{NicoKatz2024,Berke2022, Awschalom2018quantum,Awschalom2025challenges,Ladd2010quantum}.

A common way to sidestep this dilemma is to couple a fast processing qubit to a long-lived memory qubit~\cite{Morton2008solid,Benjamin2006brokered}. For example, color centers in diamond have long-lived nuclear-spin memories that are coupled to an electron-spin processing qubit, which in practice serves as a computing qubit~\cite{Taminiau2014universal,Bradley2019ten}, communication qubit~\cite{Stas2022robust,Knaut2024entanglement}, or sensing qubit~\cite{Degen2017quantum,Stas2026entanglement}. However, the dilemma returns for the two-qubit gates, especially the SWAP gate, which requires the memory qubit to couple strongly to both the processing qubit and the control pulses. Concretely, the small magnetic moments of diamond nuclear-spin memories isolate them from the magnetic spin bath and keep them coherent for more than a minute~\cite{Bradley2019ten}, but the same moments also weaken their qubit--qubit interactions and couplings to the control pulses, thus slowing down the two-qubit gates~\cite{Morley2013quantum,Bradley2019ten,Bradley2022robust,Awschalom2025challenges,Ladd2010quantum}.

In this work, we show that the negatively charged tin-vacancy (SnV) center~\cite{Iwasaki2017tin} in diamond with a deterministic \sn\ nucleus~\cite{Harris2023hyperfine,Parker2024diamond,Harris2025high} resolves this dilemma. At zero magnetic field, this strongly coupled electron--nuclear system forms a two-qubit register protected by clock transitions, while the same coupling also provides strong qubit--qubit interactions and electron-spin transition moments. We verify that these transitions are first-order insensitive to magnetic fields and measure a memory coherence time of 0.16~s at an elevated temperature of 2~K. With sub-microsecond single radio-frequency (RF) pulses, we implement high-fidelity two-qubit gates, demonstrate fast storage and retrieval of quantum states in the memory qubit, and generate entanglement between the two qubits. These results establish this platform as a quantum register that is both fast and robust, satisfying the central requirements for various quantum technologies including quantum random-access memory (QRAM)~\cite{Giovannetti2008quantum, Chen2021scalable}, repeater graph state (RGS) generation~\cite{Azuma2015all,Buterakos2017deterministic,Hilaire2021resource}, and memory-enhanced quantum sensing~\cite{Degen2017quantum,Stas2026entanglement}. 

\section{A zero-field two-qubit hyperfine register}

\begin{figure*}[t]
\centering
\includegraphics{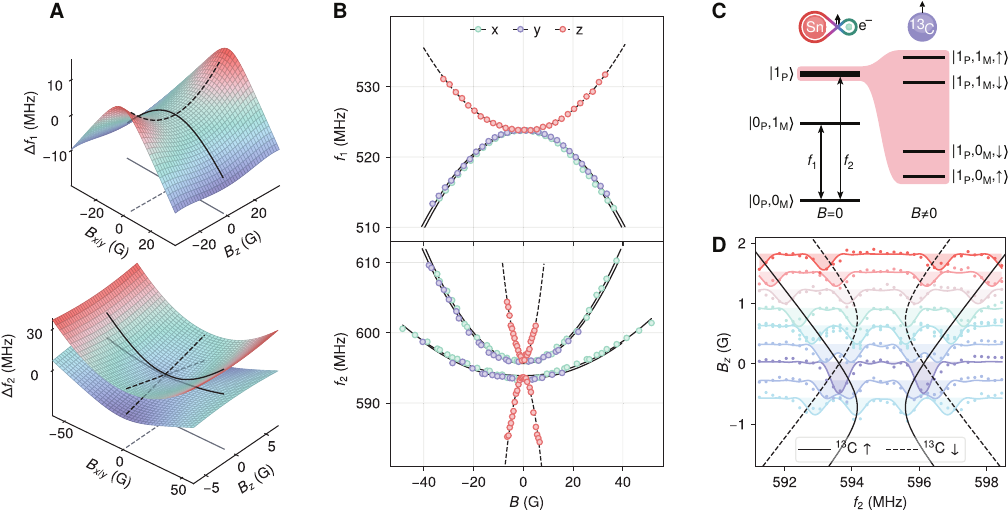}
\caption{\textbf{Magnetic-field dependence of the ground-state transitions.}
(A)~Model-predicted transition frequency shifts $\Delta f_1$ (top) and $\Delta f_2$ (bottom) as a function of transverse ($B_{x/y}$) and axial ($B_z$) magnetic fields. Black lines, the transverse (solid) and axial (dashed) sweeps in (B).
(B)~ODMR-measured frequencies of $f_1$ (top) and of the two $f_2$ lines (bottom) for fields along the $x$, $y$, and $z$ axes. Black lines, parabolic fits. Error bars are smaller than the markers.
(C)~Ground-state levels at zero field ($B=0$, left) and in a nonzero field ($B \neq 0$, right), where the \kP{1} pair separates into \kb{1}{1} and \kb{1}{0}. Each is further split by a nearby \cthirteen\ spin (third state label).
(D)~ODMR spectra of $f_2$ at nine axial fields near zero, each drawn at its $B_z$ and colored by $|B_z|$; colored lines, fit of the spectra; black lines, fit of the transition frequencies.}
\label{fig:2}
\end{figure*}

We consider the two-spin system consisting of the electron spin $\mathbf{S}$ of a negatively charged \snv\ center and its \sn\ nuclear spin $\mathbf{I}$. In the lower spin--orbit branch of the ground state (Fig.~\ref{fig:1}A), this system in a magnetic field $\mathbf{B}$ is described by the Zeeman--hyperfine Hamiltonian (Supplementary Materials~\cite{SMnote})
\begin{equation}
H = \mu_B\,\mathbf{B}\cdot\mathsf{g}\cdot\mathbf{S} + \mathbf{S}\cdot\mathsf{A}\cdot\mathbf{I},
\label{eq:H}
\end{equation}
where $\mu_B$ is the Bohr magneton, and $\mathsf{g}$ and $\mathsf{A}$ are the strain-dependent $g$-factor and hyperfine tensors. To describe this four-state manifold, we generalize the Breit--Rabi field parameter~\cite{Breit1931measurement} to this anisotropic system as
\begin{equation}
\xi = \frac{\mu_B|\mathsf{g}\cdot\mathbf{B}|}{\Delta E_\mathrm{hfs}},
\label{eq:xi}
\end{equation}
where $\mu_B|\mathsf{g}\cdot\mathbf{B}|$ is the Zeeman splitting and $\Delta E_\mathrm{hfs}$ the zero-field hyperfine splitting.

In other color-center hyperfine registers, such as the nitrogen-vacancy ($^{14}$NV)~\cite{Bradley2019ten} and silicon-vacancy ($^{29}$SiV)~\cite{Pingault2017coherent,Stas2022robust} centers, the small $\Delta E_\mathrm{hfs}$ has confined their operation to the $\xi \gg 1$ regime, where a large external magnetic field is required to optically resolve or selectively manipulate the electron--nuclear states. However, in the \snv\ center, the large $\Delta E_\mathrm{hfs}$ allows these states to be resolved and manipulated even at zero field~\cite{Harris2023hyperfine,Parker2024diamond}. This gives us access to the $\xi \ll 1$ regime, where the hyperfine interaction couples the electron and nuclear spins into an $F = 0$ singlet and an $F = 1$ triplet, with $\mathbf{F} = \mathbf{S} + \mathbf{I}$. This system forms a two-qubit quantum register with the following four eigenstates (Fig.~\ref{fig:1}A),
\begin{align}
\kb{0}{0} &= \ket{F{=}0, m_F{=}0}, \nonumber\\
\kb{0}{1} &= \ket{F{=}1, m_F{=}0}, \nonumber\\
\kb{1}{0} &= \bigl(\ket{F{=}1, m_F{=}1} 
- \ket{F{=}1, m_F{=}{-1}}\bigr)/\sqrt{2},\nonumber \\
\kb{1}{1} &= \bigl(\ket{F{=}1, m_F{=}1} 
+ \ket{F{=}1, m_F{=}{-1}}\bigr)/\sqrt{2},
\label{eq:F}
\end{align}
where the processing qubit (P) encodes the magnitude of the total spin projection $|m_F|$, and the memory qubit (M) distinguishes the two states that share this magnitude (Supplementary Materials).

At zero magnetic field, these states have no static magnetic dipole moment, so the transitions between them are first-order insensitive to magnetic fields, making them magnetic clock transitions. However, the electron's magnetic moment still couples distinct states with full strength, so an RF magnetic field can drive the transitions as fast as an electron spin. The clock transitions thus protect
the register from magnetic noise without compromising the control speed.

\begin{figure*}[t]
\centering
\includegraphics{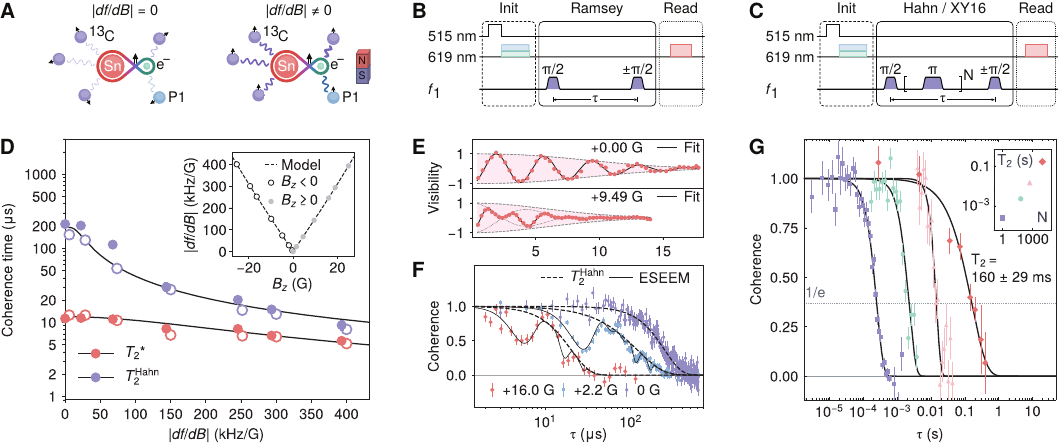}
\caption{\textbf{Memory coherence near the clock point.}
(A)~Clock-protected coherence: coupling (wavy lines) of the memory to nearby spins at the clock point (left) and in a field (right).
(B and C)~Ramsey (B) and Hahn-echo or XY16 (C) sequences. $\tau$, total evolution time; $N$, $\pi$-pulse count.
(D)~$T_2^*$ and $T_2^\mathrm{Hahn}$ from a sweep of the axial field $B_z$ (filled, $B_z \geq 0$; open, $B_z < 0$) against the sensitivity \dfdb. Black lines, field-noise model fit. Inset, \dfdb\ against $B_z$; dashed line, model fit.
(E)~Ramsey fringes at the clock point (top) and in a field (bottom). Shading, $T_2^*$ envelope; crossed dotted lines, \cthirteen-induced beat.
(F)~Hahn echoes at the clock point (a longer run than in D; $T_2^\mathrm{Hahn} = 249 \pm 5$\us) and in two fields. Solid lines, fits of the \cthirteen-induced electron spin echo envelope modulation (ESEEM); dashed lines, echo-envelope fits.
(G)~Zero-field Hahn echo (squares, $N = 1$; the run of F) and XY16 (circles, $N = 64$; triangles, $N = 512$; diamonds, fixed 17.5-\textmu s $\pi$-pulse spacing). Inset, the 1/$e$ time $T_2$ of each series against $N$, taken at $\tau = T_2$ for the fixed-spacing series. Error bars, one standard deviation.}
\label{fig:3}
\end{figure*}

\section{The anisotropic clock transitions}
In an integrated RF--optical device (Fig.~\ref{fig:1}B and figs.~\ref{fig:s_fab} and \ref{fig:s_photos}), we initialize and coherently control the register (Fig.~\ref{fig:1}C) with resonant optical pumping and RF driving (figs.~\ref{fig:s_setup} and \ref{fig:s_cpw}). We read out the state populations with chirped optical resonance excitation (CORE) measurements~\cite{Parker2024diamond}. Near zero magnetic field, a CORE measurement reveals three spectral lines for \kb{0}{0}, \kb{0}{1}, and the near-degenerate pair \kP{1}, respectively (Fig.~\ref{fig:1}C, top). We initialize the register into \kb{0}{0} by optically pumping on the \kb{0}{1} and \kP{1} lines, after which a CORE measurement shows a \kb{0}{0} state preparation of $99.3 \pm 2.4\%$. To prepare \kb{0}{1} and \kP{1}, we start from \kb{0}{0} and apply a selective RF $\pi$ pulse at $f_1$ or $f_2$, and subsequent CORE measurements show $99.3 \pm 2.3\%$ and $98.2 \pm 2.1\%$ population in the target states, respectively. The uncertainties are statistical errors of the fit, and the infidelities arise from the finite duration of the optical pulses, imperfect fidelity of the RF pulses, and from population redistribution during the optical chirp.

With these capabilities, we perform the first comprehensive magneto-optical characterization of the \snv\ center, using more than 6{,}000 CORE and optically detected magnetic resonance (ODMR) spectra taken as a function of both the strength ($\xi = 0$ to $\xi = 7.2$) and the orientation of the magnetic field. These experiments calibrate the Hamiltonian of the \snv\ and determine parameters that have been beyond the reach of simulations (figs.~\ref{fig:s_ple} to \ref{fig:s_clock} and tables~\ref{tab:s_curv} and \ref{tab:s_params}).

In the calibrated Hamiltonian, both RF transitions ($f_1$ and $f_2$) have a vanishing gradient at zero field (Fig.~\ref{fig:2}A). To measure this, we sweep the magnetic field along the emitter's $x$, $y$, and $z$ axes and obtain the transition frequencies at each field by ODMR experiments (Fig.~\ref{fig:2}B). Fitting each curve with a parabola, we get $\Delta f_1 = k_i B_i^2$, with $k_x = -8.68 \pm 0.12$~kHz/G$^2$, $k_y = -8.18 \pm 0.09$~kHz/G$^2$, and $k_z = +7.34 \pm 0.05$~kHz/G$^2$.  These curvatures make $f_1$ the flattest magnetic clock transition among all reported single optically addressable solid-state platforms (fig.~\ref{fig:s_odmr}B and table~\ref{tab:s_clocks}). 

For $f_2$, the same sweeps reveal an avoided crossing between the \kb{1}{0} and \kb{1}{1} states. To test whether this originates from a residual magnetic field, we use a strongly coupled \cthirteen\ nucleus near this emitter as an \textit{in situ} zero-field indicator that is sensitive to all field directions. In a nonzero magnetic field, this nucleus splits each of the \kb{1}{0} and \kb{1}{1} states into two sublevels, corresponding to the two \cthirteen\ spin states (Fig.~\ref{fig:2}C). The sublevels in each pair merge only when the magnetic field vector vanishes. In the axial-field sweep (Fig.~\ref{fig:2}D), the pairs merge at $B_z = 0$, confirming that the residual field is too small to cause the avoided crossing. The avoided crossing is therefore intrinsic rather than field-induced, and we attribute it to the dynamic Jahn--Teller (DJT) effect in the presence of strain, consistent with our theory model.

\section{A clock-protected long-lived memory}

\begin{figure*}[t]
\centering
\includegraphics{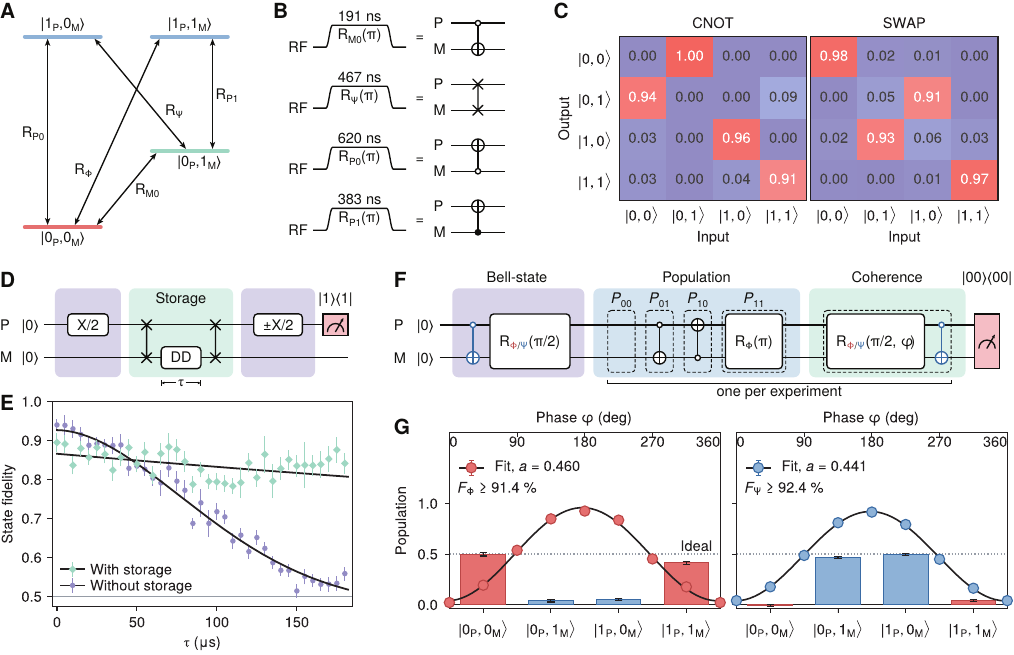}
\caption{\textbf{Fast two-qubit operations.}
(A)~Register energy levels and the RF transitions between them.
(B)~Single RF $\pi$ pulse (left) implements two-qubit gates (right). Open (filled) circles, control on \ket{0} (\ket{1}).
(C)~CNOT [$R_\mathrm{M0}(\pi)$] and SWAP [$R_\Psi(\pi)$] truth tables, corrected for preparation and readout errors, with $|x,y\rangle = \kb{x}{y}$.
(D)~Storage circuit, with dynamical decoupling (DD) of the memory for a time $\tau$.
(E)~State fidelity of a processing-qubit superposition without storage and with storage in the memory. Black lines, fits; gray line, the fully dephased state fidelity.
(F)~Bell-state circuit: preparation of $\Phi$ or $\Psi$ (blue gates for $\Psi$ only) and the state tomography.
(G)~Populations (bars, bottom axis) and coherence fringes (circles, top axis) of $\Phi$ (left) and $\Psi$ (right). Phase $\varphi$, phase of the pulse $R_{\Phi/\Psi}(\pi/2,\varphi)$ of F; black lines, fits with fringe amplitude $a$, which bounds the fidelity as $F \geq (P_a + P_b)/2 + a$, with $P_a$ and $P_b$ the populations of the Bell pair; dotted lines, the target population of 1/2. Error bars, one standard deviation.}
\label{fig:4}
\end{figure*}

The clock transitions suppress magnetic-field noise to first order and thereby prolong the memory coherence. The resultant coherence time therefore depends on the remaining sensitivity and field noise. To identify both, we apply axial fields $B_z$ to restore linear sensitivities $\dfdb \approx 2k_z|B_z|$, which couple the memory to its spin environment (Fig.~\ref{fig:3}A). We then measure the coherence of the system with Ramsey (Fig.~\ref{fig:3}B) and Hahn-echo (Fig.~\ref{fig:3}C) experiments as a function of $\dfdb$ (fig.~\ref{fig:s_coherence}).

Both the Ramsey dephasing time $T_2^*$ and the Hahn-echo coherence time $T_2^\mathrm{Hahn}$ decrease as $\dfdb$ increases (Fig.~\ref{fig:3}D). The Gaussian decay of the $T_2^*$ further shows that it is dominated by quasi-static noise~\cite{Hall2014analytic}, for which we have
\begin{equation}
T_2^* = [\sqrt{2}\pi(\sigma_{f,0}^2+\sigma_B^2\,|df/dB|^2)^{1/2}]^{-1},
\end{equation}
with $\sigma_B= 95.5 \pm 4.5$~mG the root-mean-square (rms) noise of $B_z$ and $\sigma_{f,0} = 18.9 \pm 0.6$~kHz a field-independent frequency spread. Extrapolated to the 2.8-MHz/G sensitivity that $f_1$ approaches far from the clock point, this Ramsey fit implies that the clock transition reduces the frequency noise due to $\sigma_B$ from 270~kHz to about 1~kHz and lengthens $T_2^*$ by a factor of $14$. At the clock point, magnetic-field noise along all three axes accounts for only 3\% of $\sigma_{f,0}^2$, and we attribute the rest to strain noise. We fit $T_2^\mathrm{Hahn}$ with a filter-function model, in which the Hahn echo refocuses the quasi-static noise but not the dipolar field of \cthirteen\ spins that precess at their Larmor frequency during the echo (Supplementary Materials). Because an axial field raises both the precession frequency and the sensitivity $\dfdb$ linearly, the coherence time $T_2^\mathrm{Hahn}$ falls as $1/\dfdb$. At the clock point, where both factors nearly vanish, $T_2^\mathrm{Hahn}$ reaches $212 \pm 20$\us, matching the field-independent limit of the model ($192 \pm 27$\us). The clock protection also appears in the time domain (Fig.~\ref{fig:3}, E and F): in a field, the nearby \cthirteen\ spin introduces a beating frequency on the Ramsey fringes and electron spin echo envelope modulation (ESEEM)~\cite{Rowan1965electron} on the Hahn echo, both of which vanish at the clock point.

XY16 dynamical decoupling further extends the memory coherence time at zero field to $T_2 = 160 \pm 29$~ms (Fig.~\ref{fig:3}G), about two orders of magnitude longer than the 1.57~ms reported for an SnV center at a similar temperature~\cite{Guo2023microwave}. Nevertheless, this value is limited mainly by our setup rather than by the clock transition itself: our noise model attributes 75\% of the decoherence to the decoupling-pulse errors, 14\% to magnetic noise from the experiment setup, 7\% to spin--lattice relaxation ($T_1 = 1.17 \pm 0.22$~s), and only about 3\% to the \cthirteen\ spin bath in the diamond. Moreover, the strongly coupled \cthirteen\ spin in this system amplifies the effect of the magnetic noise. It applies an effective bias field that varies from shot to shot, moving the system away from the clock point and leaving a residual first-order sensitivity of 11--25~kHz/G. We therefore expect an emitter without such a strongly coupled \cthirteen\ spin to exhibit a longer coherence time than that measured here.

\section{Fast two-qubit operations}

Two-qubit gates are convenient and fast to implement in this register. Owing to the DJT-induced avoided crossing, each RF clock transition between the register states can be driven selectively (Fig.~\ref{fig:4}A), and a single $\pi$ pulse on any of these transitions implements a two-qubit gate (Fig.~\ref{fig:4}B). Specifically, the $\pi$ pulses $R_\mathrm{M0}(\pi)$ and $R_\mathrm{P0}(\pi)$ are zero-conditioned controlled-NOT (CNOT) gates, $R_\mathrm{P1}(\pi)$ is a one-conditioned CNOT gate, and $R_\Psi(\pi)$ is a SWAP gate between the two qubits. In our current setup, the CNOT $R_\mathrm{M0}(\pi)$ takes 191~ns and the SWAP 467~ns. Because the $R_\mathrm{M0}$ transition is well separated in frequency from all other transitions, the speed of this CNOT gate is limited mainly by the available RF power. For the other transitions, however, the gate speed is limited by off-resonant crosstalk, which can be mitigated with pulse shaping (Supplementary Materials). Corrected for state-preparation and measurement (SPAM) errors, the truth tables of the CNOT and the SWAP (Fig.~\ref{fig:4}C) give mean fidelities of $95.3 \pm 1.9\%$ and $94.7 \pm 1.4\%$, respectively. Interleaved randomized benchmarking of the CNOT within the \{\kb{0}{0}, \kb{0}{1}\} subspace further provides a gate fidelity of $99.5 \pm 0.3\%$, limited by dephasing during the gate (fig.~\ref{fig:s_gates}).

To demonstrate the advantage of this register, we design an experiment to extend the coherence time of the processing qubit by storing its state in the memory qubit. As illustrated in Fig.~\ref{fig:4}D, an X/2 pulse places the processing qubit in a superposition; a SWAP transfers it into the memory, where dynamical decoupling protects it for a time $\tau$; and a second SWAP retrieves the state into the processing qubit for readout. As shown in Fig.~\ref{fig:4}E, the processing qubit on its own has a Hahn-echo coherence of $T_2^\mathrm{P} = 117 \pm 12$\us, whereby its state fidelity~\cite{Stas2022robust} falls from $94\pm 2\%$ to $53\pm 2\%$ in 175\us. When the state is instead stored and retrieved, its fidelity is $89\pm 3\%$ at zero storage time and $81\pm 1\%$ at 180\us\ (from the fit). The measured initial infidelity comes from the imperfect SWAPs, and the extended processing qubit coherence is consistent with the memory coherence time under the applied XY4 decoupling sequence.

We also demonstrate fast preparation of the maximally entangled Bell states within this register. As explained in Fig.~\ref{fig:4}F, starting from \kb{0}{0}, a single $R_\Phi(\pi/2)$ pulse in 289~ns prepares the Bell state $\Phi = (\kb{0}{0}+\kb{1}{1})/\sqrt{2}$, while a CNOT followed by an $R_\Psi(\pi/2)$ pulse in 234~ns prepares $\Psi = (\kb{0}{1}+\kb{1}{0})/\sqrt{2}$ in 425~ns. After preparation, we perform a Bell-state tomography by measuring the basis-state populations and the Bell-state coherence~\cite{Sackett2000experimental}. In particular, the analysis $\pi/2$ pulse $R_{\Phi/\Psi}(\pi/2,\varphi)$ of phase $\varphi$ in Fig.~\ref{fig:4}F maps the Bell-state coherence $\rho_{ab}$ into the population that we read out,
\begin{equation}
P(\varphi) = \frac{P_a + P_b}{2} + |\rho_{ab}|\cos(\varphi - \varphi_0),
\label{eq:bell_P}
\end{equation}
where $P_a$ and $P_b$ are the populations of the two basis states \ket{a} and \ket{b} that make the Bell state $(\ket{a}+\ket{b})/\sqrt{2}$, and $\rho_{ab}$ is the coherence between these two basis states, whose phase sets $\varphi_0$. The measured populations (Fig.~\ref{fig:4}G, bars) give $P_a$ and $P_b$, while the fitted amplitude $a$ of the fringe $P(\varphi)$ (Fig.~\ref{fig:4}G, circles) provides a lower bound on $|\rho_{ab}|$ (Supplementary Materials). Therefore, the target-state fidelity is bounded by $F \geq (P_a + P_b)/2 + a$, whereby we obtain $F_\Phi \geq 91.4 \pm 3.2\%$ and $F_\Psi \geq 92.4 \pm 2.8\%$.

\section{Benchmarking across quantum platforms}

\begin{figure*}[t]
\centering
\includegraphics{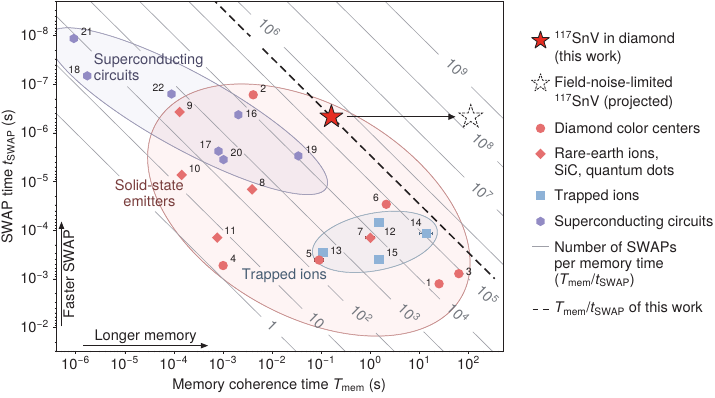}
\caption{\textbf{Memory coherence and SWAP gate speed across quantum platforms.}
Duration $t_\mathrm{SWAP}$ of the SWAP between the processing and memory qubits against the memory coherence time $T_\mathrm{mem}$, for this work and for the published quantum registers of solid-state emitters, trapped ions, and superconducting circuits. Horizontal error bars, the reported uncertainty of $T_\mathrm{mem}$. Gray lines, constant $N_\mathrm{SWAP} = T_\mathrm{mem}/t_\mathrm{SWAP}$; dashed line, $N_\mathrm{SWAP}$ of this work. Open star, field-noise-limited \snv\ without a strongly coupled \cthirteen\ spin (projected). Numbers next to the data points, the source index in table~\ref{tab:s_compare}.}
\label{fig:5}
\end{figure*}

To benchmark the performance of this system against leading quantum registers, we plot the duration $t_\mathrm{SWAP}$ of a SWAP gate between the processing and memory qubits against the memory coherence time $T_\mathrm{mem}$ (Fig.~\ref{fig:5}). Within this comparison, the registers fall along the diagonal of the plot: longer-lived memories come with slower SWAPs. In particular, superconducting circuits couple strongly to electromagnetic fields and hence to noise~\cite{Ladd2010quantum,Xiang2013hybrid}, so their SWAPs are fast, about 10~ns to 3.5\us, but their memories last at most 34~ms. Trapped ions are isolated in ultrahigh vacuum but interact only through their shared motion~\cite{Ladd2010quantum,Tan2015multi}, so their memories last up to 14~s but their SWAPs take 70 to 400\us. In other solid-state emitters, every memory that lives beyond 5~ms is a nuclear spin, whose small magnetic moment slows their SWAPs to 29\us\ or longer. 

Our register departs from this trend. With $T_\mathrm{mem} = 160$~ms and $t_\mathrm{SWAP} = 467$~ns, our register fits $N_\mathrm{SWAP} = T_\mathrm{mem}/t_\mathrm{SWAP} = 3.4 \times 10^5$ SWAP gates within the memory coherence time, the largest number to date among solid-state emitters, superconducting circuits, and trapped ions. This advantage can further increase, because the current limits are technical rather than fundamental: with reduced decoupling-pulse errors and in an emitter without a strongly coupled \cthirteen\ spin, spin--lattice relaxation at 2~K would cap $T_\mathrm{mem}$ at $2T_1 = 2.3 \pm 0.4$~s, raising $N_\mathrm{SWAP}$ to about $5 \times 10^6$. At lower temperatures, where $T_1$ should lengthen~\cite{Guo2023microwave}, our noise model predicts a field-noise limit of $T_\mathrm{mem} \approx 110$~s, or $N_\mathrm{SWAP} \approx 2 \times 10^8$ (Fig.~\ref{fig:5}, open star), even with the field noise of our present setup, which exceeds that of the \cthirteen\ spin bath.

\section{Conclusions and outlook}
We have demonstrated that a single \snv\ center forms a two-qubit quantum register that is both fast and robust. At zero magnetic field, its clock transitions protect the memory from magnetic-field noise to first order, while single RF pulses still drive these transitions at full strength through the electron's magnetic moment. Such a register is promising for various quantum technologies. For example, QRAM based on spin--photon interfaces~\cite{Chen2021scalable} requires fast and on-demand access to each memory node, and our register demonstrates this capability under fixed-spacing dynamical decoupling, where it can retrieve the stored state after any decoupling cycle. Moreover, its 467-ns SWAP writes a state into the memory 34 times faster than the 16-\textmu s transfer assumed in the theory proposal (fig.~\ref{fig:s_qram} and table~\ref{tab:s_qram}). Similarly, RGS generation requires applying local entangling gates repeatedly while the processing qubit emits the graph-state photons. With our measured gate times, the register could emit a 28-arm, 56-photon RGS in 125\us, with the two-qubit gates taking only 4\% of the time and therefore no longer being the limiting factor (table~\ref{tab:s_arm}). 

Much of this register's potential remains unexplored. Integrating the emitter into a nanophotonic cavity would enable single-shot readout of the processing qubit~\cite{Bhaskar2020experimental,Knaut2024entanglement}. A weak bias field corresponding to $\xi \approx 0.03$ would equalize the splittings between \kb{1}{0} and \kb{1}{1} in the ground- and excited-state manifolds, greatly suppressing the memory decoherence induced by optical excitation of the processing qubit~\cite{Harris2025high}, while keeping the register in the $\xi \ll 1$ regime (Supplementary Materials). The memory coherence time, currently limited mainly by decoupling-pulse errors, should increase further with more accurate pulses and lower temperatures. Finally, nearby \cthirteen\ spins, such as the one that is strongly coupled to the \snv\ center used in this work, could serve as additional memory qubits, which the clock transitions may offer new ways to control. These prospects, together with the performance demonstrated in this work, make the zero-field \snv\ register an attractive building block for future quantum technologies.

\mainreferences
\bibliography{references}

\section*{Acknowledgments}
We thank Prof. Adam Gali, Dr. Gerg\H{o} Thiering, and Dr. Meysam Mohseni from the HUN-REN Wigner Research Centre for Physics for insightful theory discussions. We also acknowledge Hidde de Bos, Dr. Ethan Arnault, Dr. Ian Christen, Dr. Yong Hu, Dr. Shi-Yuan Ma, Dr. Yuqin Duan, and Dr. Hamza Raniwala from MIT, as well as Prof. Saikat Guha from the University of Maryland, for their help during the preparation of this manuscript.
The authors used Claude Fable 5.2, GPT-6.2 Astra, and Axiomatic-AI's AxQMLib and Octo toolkit to formally verify the theoretical results in this work with the Lean4 theorem prover. D.R.E. used mit.nonlocally.org and MIT AICR as computing resources for verification. The authors also used Claude Opus 5.5 to improve the clarity of this manuscript by arranging and editing text and Python plotting code that were originally written by the authors. The authors reviewed and verified all AI-assisted output and take full responsibility for the content of this work.
\textbf{Funding:}
This work was supported by the NSF Engineering Research Center for Quantum Networks (CQN) under Award Nos.~EEC-1941583 and EEC-2550064, the NSF Grant FuSe2-2425611, and the MITRE Quantum Moonshot Program.
\textbf{Author contributions:}
Conceptualization: Y.H., I.B.W.H., M.E.T., D.R.E.; 
Methodology: Y.H., I.B.W.H., C.L., H.R.F., J.W., B.S., M.J., G.C., E.M., M.E.T., D.R.E.; 
Data curation: Y.H.;
Investigation: Y.H., H.W., S.M.P., M.E.T., D.R.E.;
Formal analysis: Y.H., M.E.T., D.R.E.;
Supervision: G.G., M.E.T., D.R.E.;
Writing -- original draft: Y.H.;
Writing -- review and editing: Y.H., H.W., J.W., M.E.T., D.R.E.
\textbf{Competing
interests:} The authors declare that they have no competing
interests.

\supplementcitations
\newlength{\smtabwidth}
\setlength{\smtabwidth}{\columnwidth}
\onecolumngrid
\vspace{12pt}
\begin{center}
{\large\bfseries Supplementary Materials}
\end{center}
\vspace{3pt}

\setcounter{section}{0}
\setcounter{figure}{0}
\setcounter{table}{0}
\setcounter{equation}{0}
\renewcommand{\thesection}{S\arabic{section}}
\renewcommand{\thefigure}{S\arabic{figure}}
\renewcommand{\thetable}{S\arabic{table}}
\renewcommand{\theequation}{S\arabic{equation}}
\renewcommand{\theHsection}{S\arabic{section}}
\renewcommand{\theHfigure}{S\arabic{figure}}
\renewcommand{\theHtable}{S\arabic{table}}
\renewcommand{\theHequation}{S\arabic{equation}}
\setcounter{secnumdepth}{1}
\raggedbottom
\frenchspacing
\thickmuskip=5mu plus 2mu
\binoppenalty=10000
\hyphenation{Table}

\newcommand{\sfig}[1]{\makebox[\textwidth][c]{\includegraphics{figures_supplement/#1}}}

\section{Sample fabrication}\label{sec:s_sample}

\begin{figure}[t]
\centering
\sfig{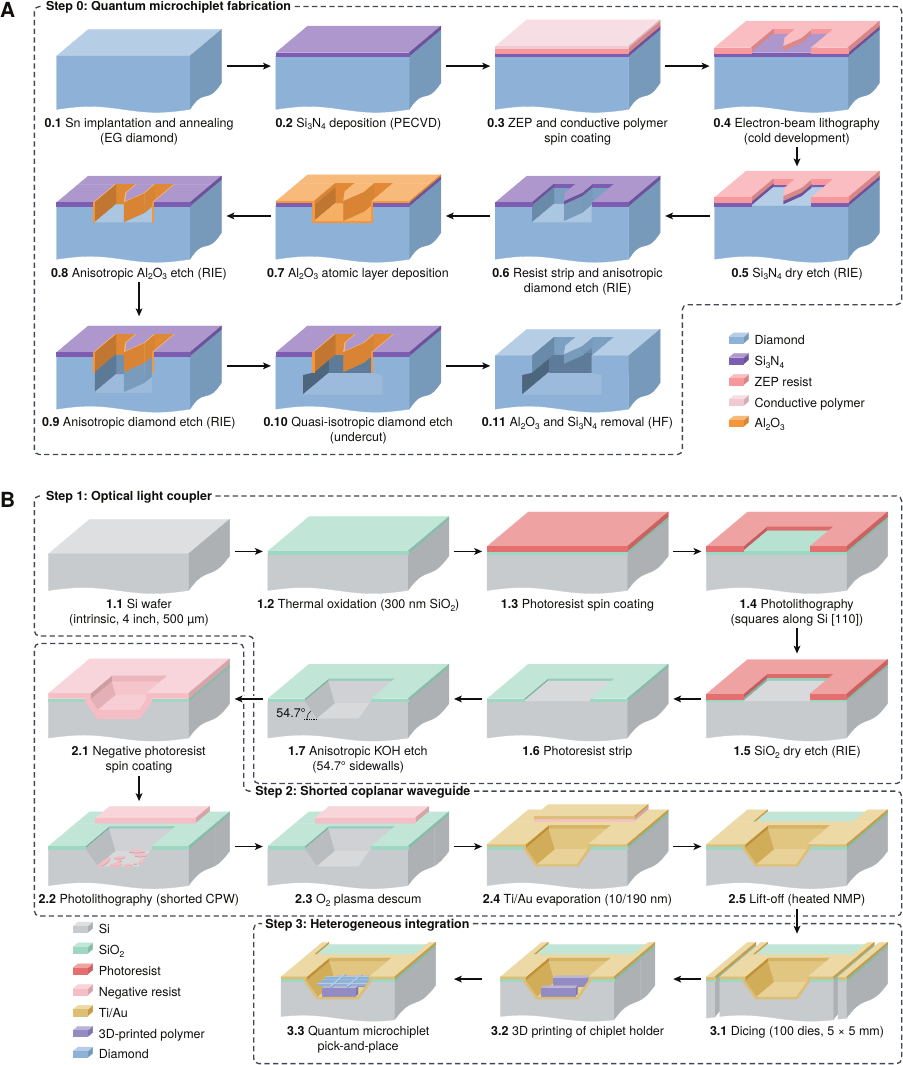}
\caption{\textbf{Fabrication process of the chiplet and the RF--optical package.}
(A)~Quantum microchiplet, drawn as a slice around one waveguide.
(B)~The RF--optical package, drawn as a block cut across one recess. EG, electronic grade; PECVD, plasma-enhanced chemical vapor deposition; NMP, $N$-methyl-2-pyrrolidone. This is not drawn to scale.}
\label{fig:s_fab}
\end{figure}

The diamond sample used in this work is an electronic-grade diamond (Element Six, [N]~$<$~5~ppb) with natural isotopic abundance, polished by Ar/Cl$_2$ reactive-ion etching (RIE) to below 1~nm roughness. We implant \sn\ ions at 350~keV and $10^{11}$~ions/cm$^2$, anneal at 1{,}200~$^\circ$C and about $10^{-7}$~mbar for 12~h, and clean in boiling tri-acid (nitric, sulfuric, and perchloric acids). We make the quantum microchiplets by a published process~\cite{Mouradian2017rectangular} (Fig.~\ref{fig:s_fab}A). Specifically, electron-beam lithography and RIE pattern a Si$_3$N$_4$ hard mask, and an anisotropic RIE opens trenches on both sides of each waveguide. Al$_2$O$_3$ from atomic layer deposition then protects the sidewalls during a second anisotropic RIE and a quasi-isotropic etch that undercuts and releases the waveguides. Finally, hydrofluoric acid removes the masks.

\begin{figure}[t]
\centering
\sfig{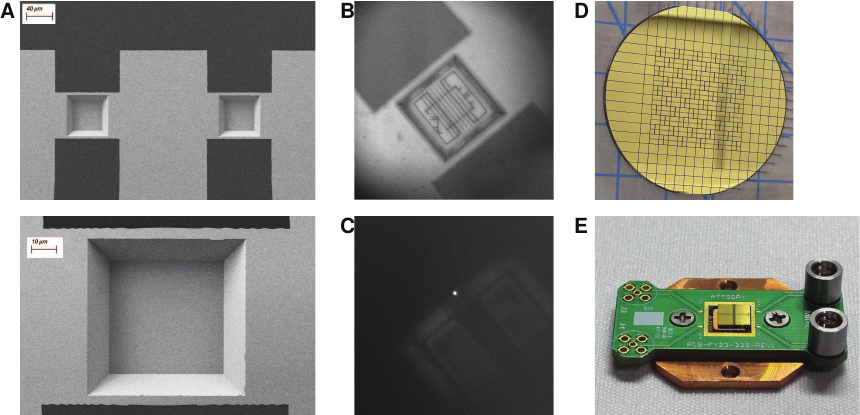}
\caption{\textbf{The fabricated device.}
(A)~Scanning electron micrographs of the gold-coated recesses.
(B)~Optical image of a fully packaged diamond chiplet.
(C)~Photoluminescence of the same chiplet under 532-nm excitation; the bright spot is the emission from multiple tin-vacancy centers in the waveguide.
(D)~The 4-inch wafer after dicing.
(E)~Assembled device.}
\label{fig:s_photos}
\end{figure}

To couple light into the diamond waveguides and deliver the control drives, we fabricate the RF--optical package from an intrinsic Si(100) wafer with 300~nm of thermal SiO$_2$ (Fig.~\ref{fig:s_fab}B). Photolithography in AZ~3312 and RIE open squares in the SiO$_2$ along Si [110], and anisotropic etching in 25\% KOH at 70~$^\circ$C for 15~min turns them into recesses with \{111\} walls, inclined by 54.7$^\circ$ to the wafer surface~\cite{Brockmeier2012surface}. We then define the shorted coplanar waveguide (CPW) by photolithography in AZ~nLOF~2020, Ti/Au evaporation, and metal lift-off, after which the gold layer aligns with the recesses (Fig.~\ref{fig:s_photos}A). A dicing saw (DISCO DAD3240) yields dies of 5~$\times$~5~mm from the 4-inch wafer. On a recess floor we 3D print a holder of two polymer bars by two-photon polymerization (UpBrix resin, \mbox{UpNano} printer). A tungsten probe breaks a quantum microchiplet from its parent diamond onto a polydimethylsiloxane (PDMS) stamp, which then places it on the holder with the ends of its waveguides pointed towards gold-coated sidewalls (Fig.~\ref{fig:s_photos}B). We mount the die on copper and wire-bond it to a printed circuit board (Fig.~\ref{fig:s_photos}E). 

\section{Experimental setup}\label{sec:s_setup}
\begin{figure}[t]
\centering
\sfig{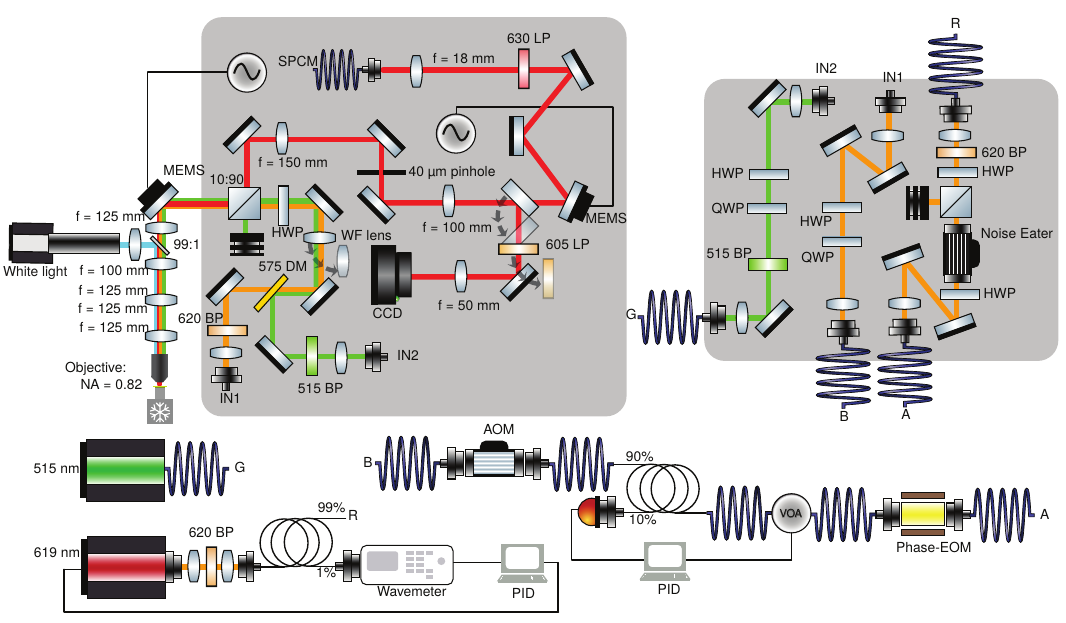}
\caption{\textbf{The optical control setup.} The upper-left schematic illustrates our scanning confocal microscope with spatially selective excitation and collection: an 8-f relay inside the cryostat images the first microelectromechanical systems (MEMS) mirror onto the back focal plane of the objective, so the mirror angle maps to the position on the sample. In the collection path, a 4-f relay with a pinhole in its intermediate image plane provides spatial filtering. Combined with the 8-f relay, it enables spatially selective excitation and collection, with the excitation spot selected by the 8-f MEMS mirror and the collection spot selected by the 4-f MEMS mirror.}
\label{fig:s_setup}
\end{figure}

The device is mounted in a closed-cycle helium cryostat (attocube attoDRY2100) equipped with a three-axis superconducting vector magnet that provides fields of up to 1~T along each axis. Piezoelectric positioners (attocube ANPx101 and ANPz102) are used to bring the emitter into focus. The optical setup is shown in Fig.~\ref{fig:s_setup}. A 619-nm laser (QTek QT-LASR-SFG-619) is frequency-locked to a wavemeter (Bristol 872A-VIS4K) and power-stabilized by a noise eater (Thorlabs NEL02A). After this, an electro-optic phase modulator (EOM; Jenoptik PM635) generates the sidebands used to control the emitter. A variable optical attenuator (VOA; Thorlabs V600PA) and an acousto-optic modulator (AOM; Fiber-Q, 633~nm) control the laser power and rapidly switch the laser on and off. A separate 515-nm repump laser (Cobolt 06-MLD) initializes the charge state of the \snv\ center. Photons emitted into the phonon sideband are collected by a single-photon counting module (SPCM; Excelitas SPCM-AQRH) after a 630-nm long-pass filter. An arbitrary waveform generator (AWG; Tektronix AWG70002B, 25~GS/s) generates the control sequences and triggers the time tagger (PicoQuant HydraHarp~400), which records the photon detection events.

The AWG output is amplified by an RF amplifier (Mini-Circuits ZHL-10M1G21W0+), whose bandwidth covers all five transitions addressed in this work (70 to 596~MHz). The amplified signal drives a coplanar waveguide (CPW) that is impedance-matched to 50~$\Omega$ up to its shorted end, which places a current antinode at the emitter. The diamond chiplet sits in a gold-coated recess embedded in the center conductor of the CPW. The same gold that couples light into the diamond waveguide therefore also carries the RF current that drives the emitter.

\begin{figure}[t]
\centering
\sfig{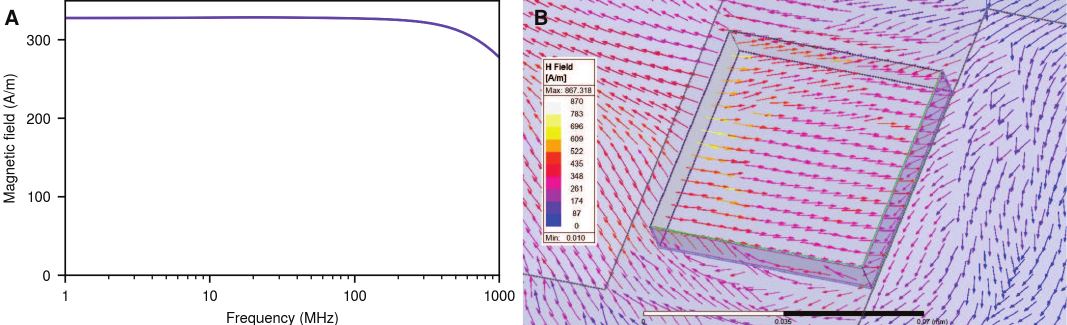}
\caption{\textbf{Simulated RF magnetic field at the emitter location.} The CPW is driven with 20~dBm. (A)~Magnitude of the magnetic field $\mathbf{H}$ at the emitter against the drive frequency. (B)~Direction of $\mathbf{H}$ at 600~MHz. The box outlines the gold-coated recess. Scale bar, 70~\textmu m.}
\label{fig:s_cpw}
\end{figure}

To determine how this current drives the register, we simulate the RF magnetic field around the recess using Ansys HFSS with a 20-dBm input at 600~MHz (Fig.~\ref{fig:s_cpw}). The current through the center conductor produces a field inside the recess, in the plane of the surface, and uniform in its direction (Fig.~\ref{fig:s_cpw}B). Combining this direction with that of the emitter's symmetry axis, the simulation thus determines axial and transversal RF field intensities at the emitter, consistent with our measurement within a factor of two.

\section{Theory model}\label{sec:s_theory}

\subsection{Hamiltonian}

We describe each orbital manifold, ground ($|^2E_g\rangle$) or excited ($|^2E_u\rangle$), by the $8\times8$ Hamiltonian of Refs.~\cite{Mohseni2025magneto,Thiering2018ab} in the orbital $\otimes$ electron $\otimes$ \sn\ nuclear Hilbert space,
\begin{align}
H ={}& -L L_z S_z + \alpha\sigma_x - \beta\sigma_y \nonumber\\
&+ \mu_B(g_S\mathbf{B}\cdot\mathbf{S} + q B_z L_z + 2\delta_f B_z S_z) + |g_n|\mu_N\mathbf{B}\cdot\mathbf{I} \nonumber\\
&+ A_\perp(S_xI_x + S_yI_y) + 2A_\parallel S_zI_z \nonumber\\
&- A_1[(S_zI_+ + S_+I_z)\sigma_+ + (S_zI_- + S_-I_z)\sigma_-] + \tfrac{1}{2}A_2(S_-I_-\sigma_+ + S_+I_+\sigma_-),
\label{eq:s_H}
\end{align}
where $L$ is the electron spin--orbit coupling constant; $\sigma_\pm = \ket{e_\pm}\langle e_\mp|$ and $\sigma_{x,y}$ act on the orbital states \ket{e_\pm} of $L_z = \pm1$; and $\alpha + i\beta$, with modulus written as $|\alpha|$ and azimuth $\phi$, describes the $E_g$ strain. Because we only measure the relative frequency of the optical transitions, the strain azimuth of the excited state is set equal to that of the ground state for convenience. The second line of the Hamiltonian considers the Zeeman interaction, which comprises electron, orbital, and nuclear terms, where $g_S = 2.0023$ is the free-electron $g$-factor, $q$ the reduced orbital moment, $|g_n| = 2.002$ the magnitude of the nuclear $g$-factor, and $\delta_f$ the correction for $g_\parallel$ due to the asymmetric Ham reduction~\cite{Thiering2018ab,Toth2025exe}. The last two lines describe the hyperfine interactions, where $A_\perp$ and $A_\parallel$ are the transversal and axial hyperfine constants, respectively, and $A_1$ and $A_2$ are the additional hyperfine constants induced by the dynamic Jahn--Teller effect.

The optical dipole is described by $\mathbf{p} = (-\sigma_x, \sigma_y, 2)$, so that the strength of an optical transition between levels $g_k$ and $e_l$ under polarization $\boldsymbol{\eta}$ is $|\langle e_l|\boldsymbol{\eta}\cdot\mathbf{p}|g_k\rangle|^2$. A transition is strong only if its two levels have predominantly the same spin state. At zero field, the strong transitions are those connecting \kP{1}, \kb{0}{1}, and \kb{0}{0} to their respective counterparts in the excited orbital, which allows us to label the optical transitions by their corresponding ground states.

With $\tan\theta = 2|\alpha|/L$, the pseudospin states of the lower spin--orbit branch can be written as
\begin{align}
\ket{{\Uparrow}} &= (\cos\tfrac{\theta}{2}\ket{e_+} - \sin\tfrac{\theta}{2}\,e^{-i\phi}\ket{e_-})\ket{{\uparrow}}, \nonumber\\
\ket{{\Downarrow}} &= (\sin\tfrac{\theta}{2}\ket{e_+} - \cos\tfrac{\theta}{2}\,e^{-i\phi}\ket{e_-})\ket{{\downarrow}}.
\end{align}

Within this doublet and ignoring the small nuclear Zeeman term, Eq.~(\ref{eq:s_H}) reduces to Eq.~(\ref{eq:H}) of the main text, where $\mathbf{S}$ is the pseudospin of the doublet, $\mathsf{g} = \mathrm{diag}(g_\perp, g_\perp, g_\parallel)$, $g_\parallel = g_S + 2(q\cos\theta + \delta_f)$, $g_\perp = g_S\sin\theta$, and
\begin{equation}
\mathsf{A} = \begin{pmatrix}
A_{\perp,\mathrm{eff}} - a_2\cos\phi & a_2\sin\phi & a_1\cos\phi \\
a_2\sin\phi & A_{\perp,\mathrm{eff}} + a_2\cos\phi & a_1\sin\phi \\
a_1'\cos\phi & a_1'\sin\phi & A_{zz}
\end{pmatrix},
\end{equation}
where $A_{zz} = 2A_\parallel$, $A_{\perp,\mathrm{eff}} = A_\perp\sin\theta$, $a_2 = A_2\sin^2(\theta/2)$, $a_1 = A_1(1 + \cos\theta)$, and $a_1' = A_1\sin\theta$. The term $a_2$, which appears only under strain ($\theta \neq 0$), makes the hyperfine interaction anisotropic in the plane normal to the symmetry axis.

To first order, the zero-field energies are
\begin{align}
E(\kb{0}{0}) &= -A_{zz}/4 - A_{\perp,\mathrm{eff}}/2, \nonumber\\
E(\kb{0}{1}) &= -A_{zz}/4 + A_{\perp,\mathrm{eff}}/2, \nonumber\\
E(\kP{1}) &= +A_{zz}/4,
\end{align}
where \kb{0}{0}, \kb{0}{1} $= (\ket{{\Uparrow\downarrow}} \mp \ket{{\Downarrow\uparrow}})/\sqrt{2}$ and the doublet \kP{1} is spanned by \ket{{\Uparrow\uparrow}} and \ket{{\Downarrow\downarrow}}. Hence $f_1 = A_{\perp,\mathrm{eff}}$ and $f_2 = (A_{zz} + A_{\perp,\mathrm{eff}})/2$, the center of the doublet. The doublet splits by
\begin{equation}
D = |\sin^2(\theta/2)A_2 + \kappa A_1^2 e^{3i\phi}|,
\end{equation}
where the $\kappa$ term arises at second order through \kb{0}{0} and \kb{0}{1}, with
\[
\kappa = \frac{1}{16}\left[\frac{(1 + \cos\theta + \sin\theta)^2}{f_2 - f_1} - \frac{(1 + \cos\theta - \sin\theta)^2}{f_2}\right].
\] Because this coupling mixes \ket{{\Uparrow\uparrow}} and \ket{{\Downarrow\downarrow}} equally, the doublet levels are $(\ket{{\Uparrow\uparrow}} \pm e^{i\chi}\ket{{\Downarrow\downarrow}})/\sqrt{2}$, with a phase $\chi$ set by the strain. For the total spin $\mathbf{F} = \mathbf{S} + \mathbf{I}$, \ket{{\Uparrow\uparrow}} and \ket{{\Downarrow\downarrow}} are \ket{F{=}1, m_F{=}{\pm1}}, and \kb{0}{0} and \kb{0}{1} are \ket{F{=}0, m_F{=}0} and \ket{F{=}1, m_F{=}0}, which gives Eq.~(\ref{eq:F}) of the main text. In the full model of Eq.~(\ref{eq:s_H}), each register state keeps more than 99.6\% of its population in this form.

Time reversal symmetry makes the RF transitions between these states magnetic clock transitions. However, an RF field still couples the levels at first order. For example, the transition matrix element $\langle 0_\mathrm{P},1_\mathrm{M}|\,g_\parallel\mu_BS_z\,|0_\mathrm{P},0_\mathrm{M}\rangle = g_\parallel\mu_B/2$ is that of an electron spin flip, so an RF field of amplitude $B_\mathrm{RF}$ along $z$ drives $f_1$ at the Rabi rate $g_\parallel\mu_BB_\mathrm{RF}/2h$, and a transverse one drives the four transitions to the doublet at a rate up to $g_\perp\mu_BB_\mathrm{RF}/2h$.

Within the doublet, $D$ couples \ket{{\Uparrow\uparrow}} and \ket{{\Downarrow\downarrow}}, which an axial field shifts by $\pm\gamma B_z/2$, with $\gamma = g_\parallel\mu_B/h$. With a \cthirteen\ that adds $\pm b/2$ to the axial field (Fig.~\ref{fig:2}C), the two $f_2$ lines lie at
\begin{equation}
f_2 \pm \tfrac{1}{2}\bigl[D^2 + \gamma^2(B_z \pm b/2)^2\bigr]^{1/2},
\label{eq:s_doublet}
\end{equation}
where the first sign selects the line and the second the \cthirteen\ state. Only at $B_z = 0$ do the two \cthirteen\ states give the same pair of lines, $(D^2 + \gamma^2b^2/4)^{1/2}$ apart. For each \cthirteen\ state, the two lines form an avoided crossing of gap $D$ centered at $B_z = \mp b/2$. For the emitter in the main text, they bend within about $D/\gamma = 0.48$~G of this center and are linear in the axial field beyond it, with slopes $\pm\gamma/2$.

\begin{table}[t]
\caption{\textbf{Curvatures of the parabolic fits of Fig.~\ref{fig:2}B.} Values are in kHz/G$^2$, with the fit uncertainty (one standard deviation) in parentheses.}
\label{tab:s_curv}
\centering
\begin{minipage}{\smtabwidth}
\begin{ruledtabular}
\begin{tabular}{cccc}
Field axis & $f_1$ & $f_2$, lower line & $f_2$, upper line \\
\hline
$x$ & $-8.68(12)$ & $+3.06(7)$ & $+10.43(11)$ \\
$y$ & $-8.18(9)$ & $+3.2(2)$ & $+9.9(2)$ \\
$z$ & $+7.34(5)$ & $-229(9)$ & $+192(6)$ \\
\end{tabular}
\end{ruledtabular}
\end{minipage}
\end{table}

The excited manifold reduces in the same way. The \kb{0}{1} and \kb{0}{0} lines lie $d_{21}$ and $d_{31}$ above the \kP{1} line. To first order, $(d_{21} + d_{31})/2 = -A_\mathrm{PLE}$, with $A_\mathrm{PLE} = (A_{zz}^e - A_{zz}^g)/2$, and $d_{31} - d_{21} = f_1 - A_{\perp,\mathrm{eff}}^e$.

\subsection{Anisotropic Breit--Rabi field parameter}

The parameter $\xi$ in Eq.~(\ref{eq:xi}) of the main text is a generalization of the isotropic Breit--Rabi field parameter (defined as $(g_J-g_I)\mu_BB/\Delta E_\mathrm{hfs}$~\cite{Breit1931measurement}) and compares the total splittings, largest minus smallest eigenvalue, of the two terms of Eq.~(\ref{eq:H}). The Zeeman term is $\mu_B|\mathsf{g}\cdot\mathbf{B}|\,\hat{\mathbf{n}}\cdot\mathbf{S}$, with $\hat{\mathbf{n}}$ the unit vector along $\mathsf{g}\cdot\mathbf{B}$, so its eigenvalues are $\pm\mu_B|\mathsf{g}\cdot\mathbf{B}|/2$. The hyperfine levels run from \kb{0}{0} to the upper level of the \kP{1} doublet, so $\Delta E_\mathrm{hfs} = h(f_2 + D/2)$, or $h(A_{zz} + A_{\perp,\mathrm{eff}} + D)/2$ to first order. Neither splitting depends on the basis, and $\Delta E_\mathrm{hfs}$ depends on the whole tensor $\mathsf{A}$. With the constants of Table~\ref{tab:s_params}, $\Delta E_\mathrm{hfs}/h$ is 595.4~MHz from Eq.~(\ref{eq:H}) and 595.5~MHz from Eq.~(\ref{eq:s_H}), against 595.55~MHz from the measured lines for this particular emitter. Hence $\xi$ grows by $4.78\times10^{-3}$ per gauss along $z$ and by $2.99\times10^{-3}$ per gauss normal to it, and $\xi = 1$ at $209 \pm 3$~G and $334 \pm 5$~G, respectively, with the uncertainties of $g_\parallel$ and $g_\perp$.

The singlet and triplet states describe the $\xi \ll 1$ regime up to about $\xi = 0.1$ in every direction, which is 21~G along $z$ or 33~G normal to it, where every level of the model is still at least 88\% its zero-field level (for \kP{1}, the zero-field doublet), and at least 99.5\% with the field along $z$. The field sweep of Fig.~\ref{fig:3}D ($\xi < 0.13$) and the spectra of Fig.~\ref{fig:2}D ($\xi < 0.01$) lie in this regime, the ODMR sweeps of Fig.~\ref{fig:2}B ($\xi < 0.2$) reach its edge in transverse fields, and the 72 photoluminescence excitation (PLE) maps of the model calibration fit run from zero field to $\xi = 7.2$.

\subsection{Model calibration}

\begin{figure}[t]
\centering
\sfig{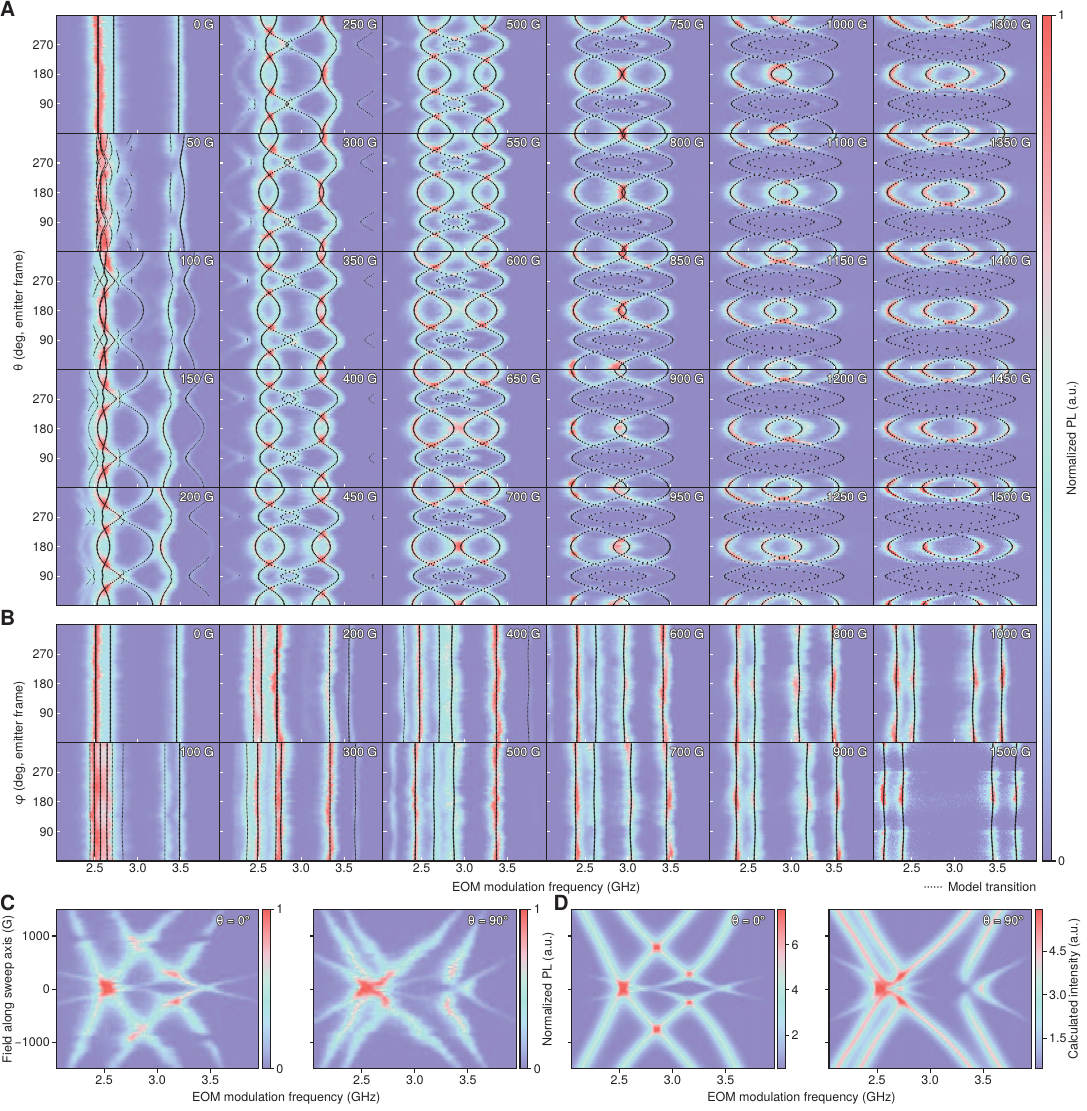}
\caption{\textbf{Magneto-PLE spectra.}
(A)~PLE maps with the field rotated in a plane containing the emitter symmetry axis, at 30 field magnitudes.
(B)~The same maps with the field rotated in the plane normal to the axis, at 12 magnitudes. Black dots in (A) and (B), transitions of the fitted Hamiltonian.
(C)~PLE maps with the field swept along the emitter axis and normal to it.
(D)~Calculated maps for the sweeps in (C). PL, photoluminescence.}
\label{fig:s_ple}
\end{figure}

\begin{figure}[t]
\centering
\sfig{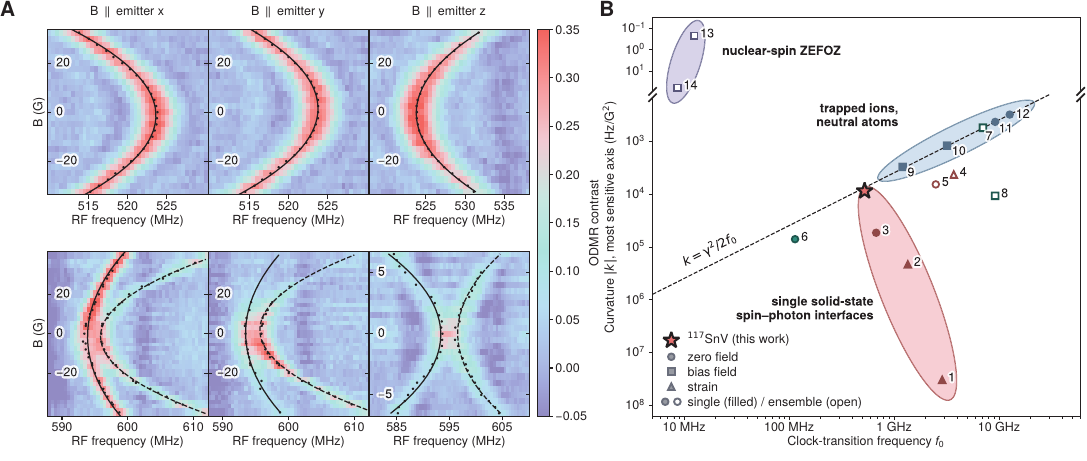}
\caption{\textbf{Magneto-ODMR and comparison of clock transitions.}
(A)~ODMR maps of $f_1$ (top) and of the $f_2$ doublet (bottom) with the field along the emitter $x$, $y$, and $z$ axes. Black dots, fitted transition frequencies. Black lines, parabolic fits.
(B)~Curvature $|k|$ against clock-transition frequency $f_0$. Numbers next to the data points, the source index in Table~\ref{tab:s_clocks}. Shaded regions, classes of platform (ZEFOZ, zero first-order Zeeman); green markers, solid-state systems without an optical interface; dashed line, $k = \gamma^2/2f_0$ for $g = 2$.}
\label{fig:s_odmr}
\end{figure}

The model calibration fit uses 6{,}612 CORE spectra in 72 maps up to 1{,}500~G and 174 ODMR spectra up to $\pm50$~G. Representative spectra are displayed in Fig.~\ref{fig:s_ple} and Fig.~\ref{fig:s_odmr}A. Specifically, the parameter $D$ comes from a global fit of 18 low-power spectra that separates it from the two most strongly coupled \cthirteen\ spins. The fit adjusts the effective fields of these two \cthirteen\ spins together with $D$ and gives $1.54 \pm 0.01$~G and $0.31 \pm 0.01$~G for them. The Ramsey beats of $f_1$ give $1.448 \pm 0.006$~G and $0.346 \pm 0.004$~G for the same spins (Sec.~\ref{sec:s_coherence}). These two sets of values do not agree perfectly, because the hyperfine tensor of the \cthirteen\ acts differently on the two transitions.

We fit by global nonlinear least squares in two stages. We first fit the ground state from the RF data, then fit the excited state from the full PLE maps with the ground state fixed. In the second stage, we do not extract PLE peaks, because doing so would introduce errors through assumptions on the number and intensities of the peaks. Instead, we describe each spectrum by Lorentzian lines of free amplitude at all the transitions that the model allows. With one frequency offset per spectrum to follow the spectral diffusion, we make sure that only the relative line positions carry parameters. The total uncertainty combines a statistical part, from the RF covariance and a leave-one-out estimate over eight groups of maps, with a systematic part, from 29 repetitions of the fit under alternative analysis choices.

The measured data cannot determine every constant of the Hamiltonian. For example, $|\alpha|/L$ can only be observed as a single ratio, so we hold $L$ at the published value and try to determine $\alpha$. Likewise, the data give $g_\parallel$, not $q$ and $\delta_f$ separately, so we hold $\delta_f$ and report only $g_\parallel$. Also, we hold $A_1^e$ and $A_2^e$ at their density-functional-theory (DFT) values, because when they are freed, they improve the fit to the PLE maps but cause effects (splitting the excited doublet) that contradict our measurements. For $A_1^g$ and $A_2^g$, the parameter $D$ fixes one combination of them ($A_2^g = 11.98 + 0.0260\,(A_1^g)^2$ in MHz with the other constants held), and the RF sweeps restrict $|A_1^g|$ to between 4.6 and 7.3~MHz. We hold $A_1^g = +6.8$~MHz within this range. A second solution with the opposite signs of $A_1^g$ and $\phi$ fits nearly as well (Table~\ref{tab:s_params}).

\begin{figure}[t]
\centering
\sfig{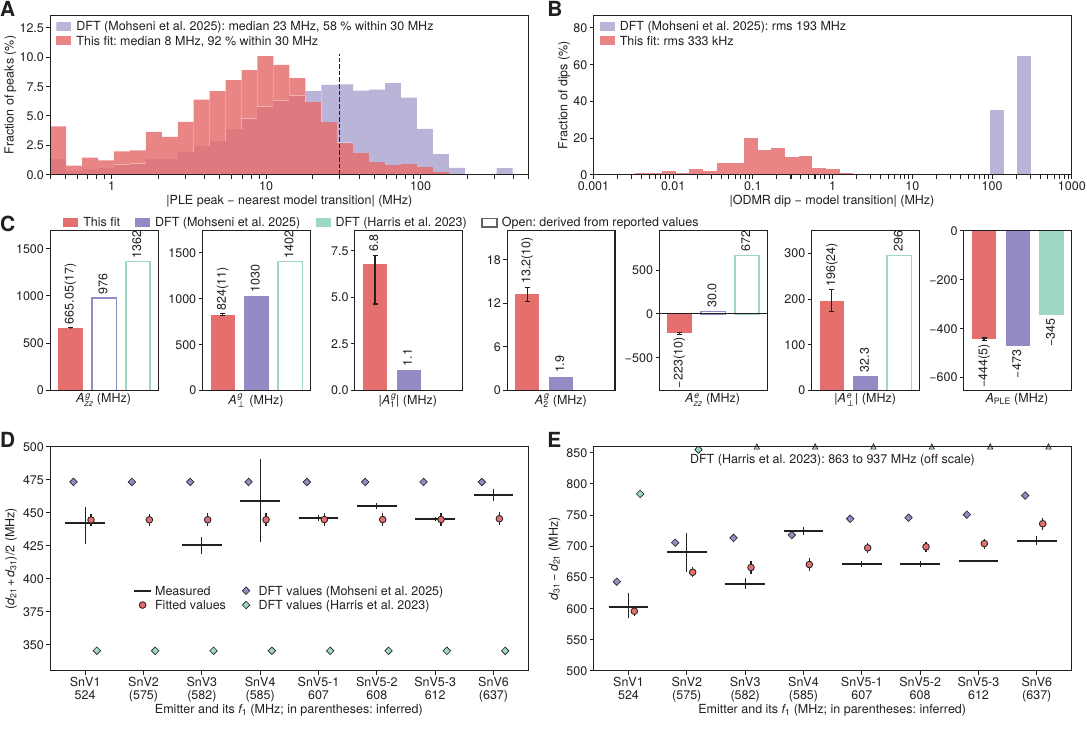}
\caption{\textbf{Comparison between the fitting results and DFT predictions.}
(A)~Absolute difference between each isolated PLE peak and the nearest strong model transition (72 maps). Dashed line, 30~MHz.
(B)~The same difference for the 240 ODMR dips of Fig.~\ref{fig:s_odmr}A.
(C)~Constants of this fit and of DFT: solid bars, fitted or reported; open bars, derived from reported values.
(D and E)~Zero-field lines of the six emitters (SnV5-1, SnV5-2, and SnV5-3 are the same emitter SnV5 in three cooldowns). Error bars, total uncertainty of this fit and fit uncertainty of the measured lines.}
\label{fig:s_fit}
\end{figure}

With these constants, 92\% of the CORE peaks lie within 30~MHz of a strong model transition (Fig.~\ref{fig:s_fit}A), and the 240 ODMR dips of the maps in Fig.~\ref{fig:s_odmr}A deviate by 333~kHz rms from the fitted lines. By contrast, the DFT constants at the same strain, with the same offsets and fields, give 58\% for the PLE peaks and 193~MHz rms for the ODMR dips.

\begin{table}[t]
\caption{\textbf{Constants of the fit against DFT.} Values are in MHz unless stated, with the total uncertainty in parentheses. $\dagger$ marks values derived from reported ones, using $A_{zz} = 2A_\parallel$~\cite{Mohseni2025magneto} and, for a Fermi-contact term $A_\mathrm{FC}$ and a traceless dipolar tensor of strength $A_\mathrm{DD}$, $A_{zz} = A_\mathrm{FC} + A_\mathrm{DD}$ and $A_\perp = A_\mathrm{FC} - A_\mathrm{DD}/2$~\cite{Harris2023hyperfine}. $A_2^g$ is the value at $A_1^g = +6.8$~MHz. The sign of $A_\perp^e$ assumes parallel excited and ground strains.}
\label{tab:s_params}
\begin{ruledtabular}
\begin{tabular}{llllllll}
\multicolumn{4}{l}{Ground state} & \multicolumn{4}{l}{Excited state} \\
\cline{1-4}\cline{5-8}
Constant & This fit & DFT~\cite{Mohseni2025magneto} & DFT~\cite{Harris2023hyperfine} & Constant & This fit & DFT~\cite{Mohseni2025magneto} & DFT~\cite{Harris2023hyperfine} \\
\hline
$A_{zz}^g = 2A_\parallel^g$ & 665.05(17) & 976.0$^\dagger$ & 1{,}362.4$^\dagger$ & $A_{zz}^e = 2A_\parallel^e$ & $-222.9(9.5)$ & 30.0$^\dagger$ & 672.4$^\dagger$ \\
$A_{\perp,\mathrm{eff}}^g$ & 524.21(8) & & & $A_{\perp,\mathrm{eff}}^e$ & $-71.7(8.1)$ & & \\
$A_\perp^g$ & 824(11) & 1{,}029.7 & 1{,}402.4$^\dagger$ & $A_\perp^e$ & $-196(24)$ & 32.3 & 295.8$^\dagger$ \\
$|A_1^g|$ & not determined; 4.6--7.3 & 1.1 & & $A_1^e$ & not determined & 0.1 & \\
$A_2^g$ & 13.2(1.0) & 1.9 & & $A_2^e$ & not determined & $-0.43$ & \\
$\phi$ (deg) & $-76.2(7.2)$ or $+83.1$ & & & $A_\mathrm{PLE}$ & $-444.0(4.8)$ & $-473.1$ & $-345.0$ \\
$\sin\theta_g = g_\perp^g/g_S$ & 0.636(9) & & & $\sin\theta_e = g_\perp^e/g_S$ & 0.365(10) & & \\
$|\alpha^g|$ (GHz) & 342.0(8.0) & & & $|\alpha^e|$ (GHz) & 588.6(18.2) & & \\
$L^g$ (GHz) & 830, fixed~\cite{Rosenthal2023microwave} & & & $L^e$ (GHz) & 3{,}000, fixed~\cite{Iwasaki2017tin} & & \\
$g_\parallel^g$ & 2.032(30) & & & $g_\parallel^e$ & 2.470(38) & & \\
 & & & & $g_\parallel^e - g_\parallel^g$ & 0.437(16) & & \\
\end{tabular}
\end{ruledtabular}
\end{table}

Compared with the DFT constants of Ref.~\cite{Mohseni2025magneto} (Table~\ref{tab:s_params}, Fig.~\ref{fig:s_fit}C), our $A_{zz}^g$ and $A_\perp^g$ are 32\% and 20\% smaller, $A_{zz}^e$ has the opposite sign and 7.4 times the magnitude, and $|A_\perp^e|$ is 6.1 times larger. The DFT $A_1^g$ and $A_2^g$ give $D = 0.21$~MHz with our other constants, so the measured $D$ implies an $A_2^g$ that is $6.9 \pm 0.5$ times larger, and the RF sweeps imply an $|A_1^g|$ that is 4.2 to 6.6 times larger. 

The two published DFT calculations differ by 386~MHz in $A_{zz}^g$, and the measured lines settle the disagreement: $2f_2 - f_1 = 665.7$~MHz lies below both. The $A_\mathrm{PLE}$ of this fit compares with the measured $-445 \pm 9$~MHz and $-459 \pm 3$~MHz~\cite{Harris2023hyperfine} and $|A_\mathrm{PLE}| = 452 \pm 7$~MHz~\cite{Parker2024diamond}. The orbital Zeeman reductions are measured as $q\cos\theta + \delta_f = (g_\parallel - g_S)/2 = +0.015 \pm 0.015$ in the ground state and $+0.234 \pm 0.019$ in the excited state, against 0.13 and 0.33 from the constants of Ref.~\cite{Thiering2018ab} at this strain.

The sign of $A_{zz}^e$ reverses the order of the hyperfine levels in the excited state. In the ground state, \kb{0}{0} lies lowest and \kP{1} highest, and both DFT calculations give the same order in the excited state. In the fit, by contrast, \kP{1} lies lowest in the excited state, with \kb{0}{1} and \kb{0}{0} 76~MHz and 147~MHz above it. Earlier optical spectroscopy measured $A_\mathrm{PLE}$, the difference between the two manifolds~\cite{Harris2023hyperfine,Parker2024diamond}, which does not fix this order. Here, the RF lines give the ground-state constants, and the PLE maps then give those of the excited state separately. 

To test this result, we consider the parameters measured on six \snv\ emitters, SnV1 to SnV6 (Fig.~\ref{fig:s_fit}, D and E), with SnV1 being the emitter of the main text. Because the only emitter-specific parameter here is the strain, we set it so that this fit reproduces each $f_1$, with the ratio of excited to ground strain held. The rms deviations in $(d_{21} + d_{31})/2$ and $d_{31} - d_{21}$ are 12~MHz and 31~MHz for this fit and, at the same strain, 28~MHz and 60~MHz for DFT~\cite{Mohseni2025magneto} and 103~MHz and 205~MHz for DFT~\cite{Harris2023hyperfine}.

\subsection{Clock-transition comparison}

To compare $f_1$ with the magnetic clock transitions of the literature, Fig.~\ref{fig:s_odmr}B plots the curvature $|k|$ of each transition along its most field-sensitive axis, where $\delta f = kB^2$ at the clock point. For \snv\ we take the $B^2$ coefficient along $x$ (Table~\ref{tab:s_curv}), which is the least favorable choice. We draw 14 clock transitions from peer-reviewed works, listed in Table~\ref{tab:s_clocks} with their magnetic fields and their curvatures relative to that of $f_1$. Within this comparison, $f_1$ is the flattest clock transition of a single optically addressable solid-state spin.

\begin{table}[t]
\caption{\textbf{Magnetic clock transitions across platforms.} Labels, the numbers in Fig.~\ref{fig:s_odmr}B; $B_0$, magnetic field of the clock point. $\dagger$ marks curvatures computed from the published Hamiltonian. NV, nitrogen-vacancy center; VV$^0$, neutral divacancy; YSO, Y$_2$SiO$_5$; P1, substitutional nitrogen; ZEFOZ, zero first-order Zeeman.}
\label{tab:s_clocks}
\begin{ruledtabular}
\begin{tabular}{rlllllr}
Label & System & $f_0$ (MHz) & $B_0$ (G) & $|k|$ (Hz/G$^2$) & Ratio to this work & Ref. \\
\colrule
 & \snv\ (this work) & 524 & 0 & $8.68(12)\times10^{3}$ & 1 & \\
\colrule
\multicolumn{7}{l}{Single solid-state spin--photon interfaces} \\
1 & NV & 2{,}870 & 0 & $3.27\times10^{7}$ & $3.8\times10^{3}$ & \cite{Jamonneau2016competition} \\
2 & SiC VV$^0$ & 1{,}352 & 0 & $2.13\times10^{5}$ & 25 & \cite{Onizhuk2021probing} \\
3 & $^{171}$Yb:YVO$_4$ & 675 & 0 & $5.36\times10^{4}$ & 6.2 & \cite{Ruskuc2022nuclear} \\
\colrule
\multicolumn{7}{l}{Solid-state ensembles with an optical interface} \\
4 & Cr(IV) molecule & 3{,}700 & 0 & $4.24\times10^{3}$\,$^\dagger$ & 0.49 & \cite{Bayliss2022enhancing} \\
5 & $^{171}$Yb:YSO & 2{,}497 & 0 & $6.52\times10^{3}$\,$^\dagger$ & 0.75 & \cite{Nicolas2023coherent} \\
\colrule
\multicolumn{7}{l}{Solid state without an optical interface} \\
6 & $^{15}$N P1 & 114 & 0 & $7.1\times10^{4}$ & 8.2 & \cite{Kong2020kilohertz} \\
7 & Bi:Si & 7{,}032 & 798 & 552\,$^\dagger$ & 0.064 & \cite{Wolfowicz2013atomic} \\
8 & HoW$_{10}$ & 9{,}180 & 236 & $1.07\times10^{4}$ & 1.2 & \cite{Shiddiq2016enhancing} \\
\colrule
\multicolumn{7}{l}{Trapped ions and neutral atoms} \\
9 & $^{9}$Be$^{+}$ & 1{,}207 & 119 & $3.05\times10^{3}$ & 0.35 & \cite{Langer2005long} \\
10 & $^{43}$Ca$^{+}$ & 3{,}200 & 146 & $1.20\times10^{3}$ & 0.14 & \cite{Harty2014high} \\
11 & $^{133}$Cs & 9{,}193 & 0 & 427\,$^\dagger$ & 0.049 & \cite{Manetsch2025tweezer} \\
12 & $^{171}$Yb$^{+}$ & 12{,}643 & 0 & 311 & 0.036 & \cite{Wang2021single} \\
\colrule
\multicolumn{7}{l}{Nuclear-spin ZEFOZ} \\
13 & Eu:YSO & 12.5 & 13{,}000 & 0.217 & $2.5\times10^{-5}$ & \cite{Zhong2015optically} \\
14 & Pr:YSO & 8.65 & 783 & 62\,$^\dagger$ & $7.1\times10^{-3}$ & \cite{Fraval2004method} \\
\end{tabular}
\end{ruledtabular}
\end{table}

\section{The $\xi \gg 1$ regime}\label{sec:s_zeeman}

\begin{figure}[t]
\centering
\sfig{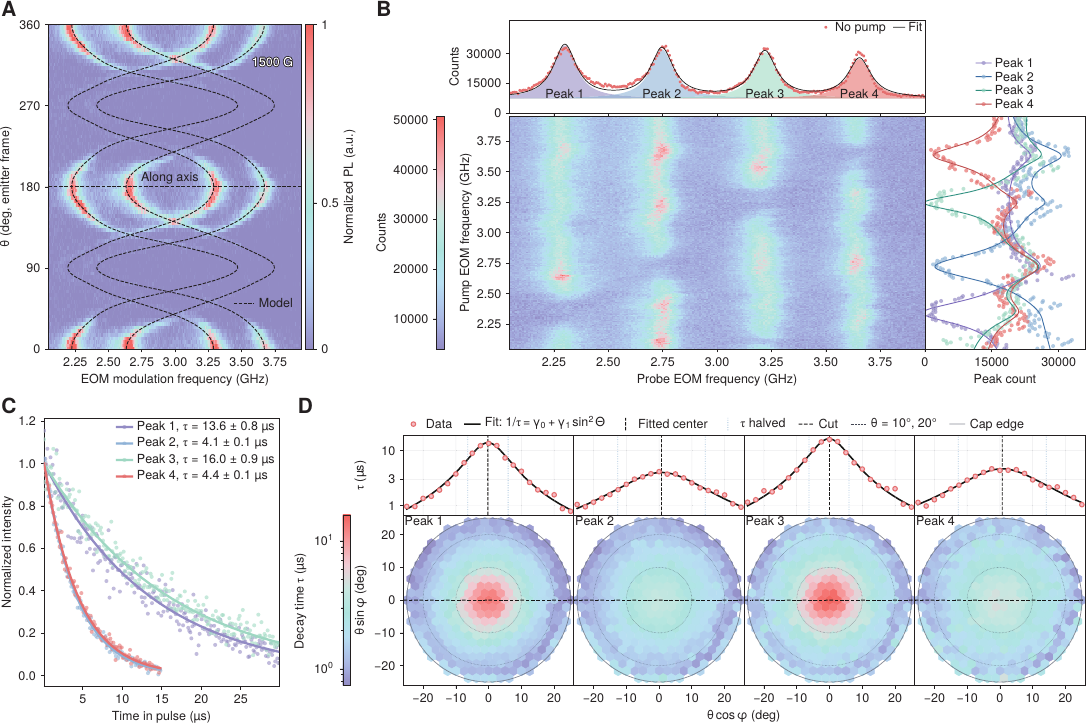}
\caption{\textbf{Optical properties in the $\xi \gg 1$ regime.}
(A)~Magneto-PLE at $|B| = 1{,}500$~G against the angle $\theta$ of the field from the symmetry axis. Black dashed curves, the four bright lines of the fitted model. Black horizontal line, the PLE frame when the magnet is aligned to the emitter symmetry axis.
(B)~Pump--probe PLE with the field near the axis: spectra after a resonant pump against the pump frequency (center), the spectrum without the pump (top), and cuts along each peak's center frequency line (right).
(C)~Photoluminescence decay under a resonant pulse on each line, with exponential fits.
(D)~Decay time $\tau$ of the four lines over a 25$^\circ$ map of field directions about the symmetry axis (bottom) and along the dashed line (top), with fits (black).}
\label{fig:s_zeeman}
\end{figure}

To characterize the emitter-specific parameters, we work in the $\xi \gg 1$ regime, where the electron and nuclear spin characteristics are well separated. Specifically, every eigenstate of the model is at least 97\% a single electron--nuclear product state for $\xi \geq 3$. With the field along $z$, this fraction is at least 92\% at 300~G ($\xi = 1.4$) and 99.6\% at 1{,}500~G ($\xi = 7.2$), where four lines dominate the PLE. We use these lines to compare the cyclicities of the optical transitions (the number of optical cycles completed before the spin state changes) and to locate the symmetry axis of the emitter, which defines the $z$ axis in this work.

The cyclicity is largest when the magnetic field is aligned with the symmetry axis. A field tilted from this axis by an angle $\Theta$ has a transverse component that mixes the spin states and opens a spin-flip channel, so population is pumped out faster under resonant excitation. We therefore identify the symmetry axis as the field direction along which a line remains bright the longest. As the field is rotated through this axis (Fig.~\ref{fig:s_zeeman}A), the lines follow the model of Sec.~\ref{sec:s_theory} and fade toward $\theta = 90^\circ$ and $270^\circ$, where the cyclicity is reduced. With the field near the axis, pumping any one line dims it far more than the other three (Fig.~\ref{fig:s_zeeman}B), indicating that each line has its own ground state.

To measure this optical pumping time, we set a field of 1{,}500~G along a chosen direction close to the symmetry axis and locate the four lines with a chirped PLE scan. After a 515-nm repump pulse, we then apply a resonant pulse to each line in turn. During each pulse, the photoluminescence decays as the emitter is pumped off the addressed line, and an exponential fit gives the decay time $\tau$, which tracks its cyclicity (Fig.~\ref{fig:s_zeeman}C). We repeat this measurement at 367 field directions, which form a hexagonal grid with a spacing of 2.5$^\circ$ over a cap of half-angle 25$^\circ$ around an earlier estimate of the axis (Fig.~\ref{fig:s_zeeman}D).

For every line, $\tau$ is longest near the center of the cap and falls as the field tilts away from it in any direction. Because the spin-flip rate grows as the square of the transverse field component, we describe each map by $1/\tau = \gamma_0 + \gamma_1 \sin^2\Theta$, where $\gamma_0$ is the pumping rate with the field on the axis, $\gamma_1\sin^2\Theta$ the rate added by the misalignment, and $\Theta$ the angle of the field from an axis whose direction is a free parameter of the fit. For peaks 1 to 4, fits along the cut of Fig.~\ref{fig:s_zeeman}D (top) give $1/\gamma_0 = 14.0 \pm 0.2$\us, $4.01 \pm 0.06$\us, $16.5 \pm 0.2$\us, and $4.7 \pm 0.1$\us, and $\tau$ halves at $\Theta = \arcsin\sqrt{\gamma_0/\gamma_1}$, about 6$^\circ$, 13$^\circ$, 6$^\circ$, and 13$^\circ$ from the axis. A joint fit of the four maps with one shared axis fixes the symmetry axis to within 1$^\circ$.

\section{The $\xi \ll 1$ regime}\label{sec:s_clock}

\begin{figure}[t]
\centering
\sfig{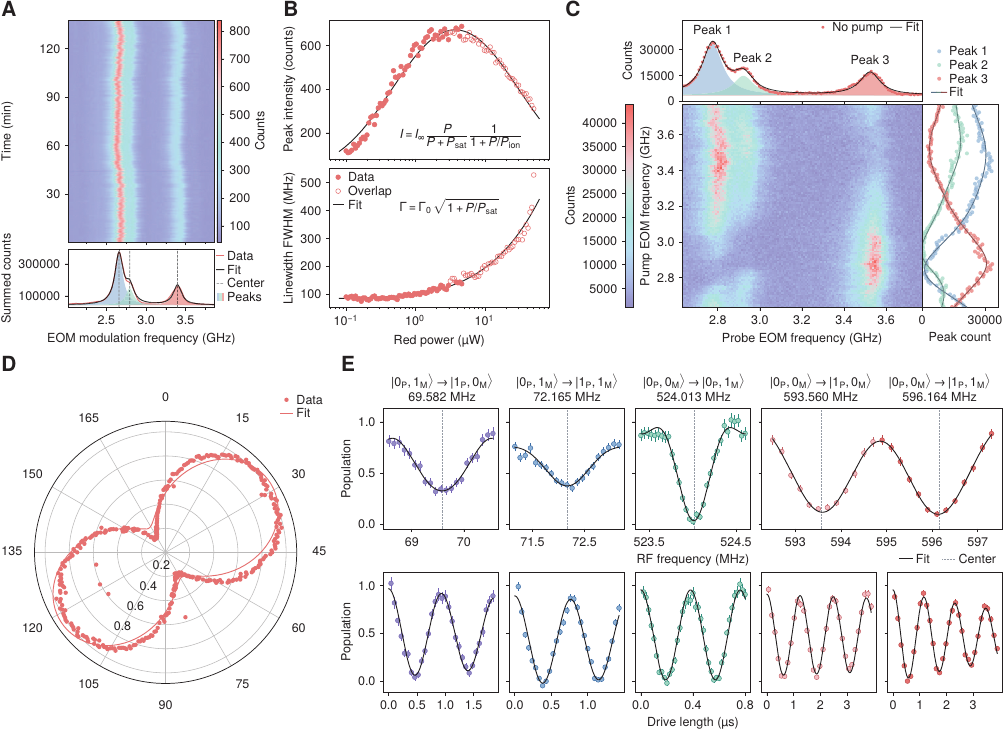}
\caption{\textbf{Calibration of the emitter at zero field.}
(A)~PLE spectra every 15~s for 2.3~h (top) and their sum (bottom) with a three-Lorentzian fit.
(B)~Fitted peak intensity (top) and full width at half maximum (FWHM, bottom), averaged over the three lines, against laser power.
(C)~Pump--probe PLE: spectra after a resonant pump against the pump frequency (center), the spectrum without the pump (top), and cuts along each peak's center frequency line (right).
(D)~PLE signal against the angle of the excitation half-wave plate, with a dipole fit.
(E)~ODMR spectra of the transitions at zero field (top) and their Rabi oscillations (bottom). Black lines, fits. Error bars, one standard deviation.}
\label{fig:s_clock}
\end{figure}

To characterize the optical properties of this emitter in the $\xi \ll 1$ regime, we perform experiments at zero magnetic field (Fig.~\ref{fig:s_clock}). The inversion symmetry of the Group IV color centers allows the optical transitions of this emitter to stay stable over the 2.3~h of Fig.~\ref{fig:s_clock}A. To choose the optical power for the experiments in the main text, we measure the power dependence of the three lines (Fig.~\ref{fig:s_clock}B) as a function of laser power. With increasing power, the peak intensity saturates and then falls, which we attribute to ionization due to the resonant laser. We therefore run the register at powers near the maximum intensity. Pumping an optical line empties its corresponding ground state and fills the other states (Fig.~\ref{fig:s_clock}C). In particular, a pump on the line of peak~3 makes this peak dim and peaks 1 and 2 brighten, whereas a pump on the lines of peaks 1 and 2 makes these peaks dim and peak~3 brighten. The excitation polarization can be optimized by rotating the excitation half-wave plate. The optical brightness response is that of one optical dipole (Fig.~\ref{fig:s_clock}D), so we set the plate to excite the bright axis for maximum excitation efficiency.

We also characterize the RF properties in this regime. Figure~\ref{fig:s_clock}E shows the five RF transitions of Fig.~\ref{fig:4}A, in order of frequency: $R_\Psi$ (\kb{0}{1} to \kb{1}{0}), $R_\mathrm{P1}$ (\kb{0}{1} to \kb{1}{1}), $R_\mathrm{M0}$ ($f_1$, \kb{0}{0} to \kb{0}{1}), $R_\mathrm{P0}$ (\kb{0}{0} to \kb{1}{0}), and $R_\Phi$ (\kb{0}{0} to \kb{1}{1}). Rabi scans on these transitions give $\pi$ times of 467~ns, 383~ns, 191~ns, 620~ns, and 579~ns. We drive $R_\mathrm{M0}$ at the full RF amplitude of our setup and all the others at reduced amplitudes to keep them selective (Sec.~\ref{sec:s_gates}). For the two transitions that start from \kb{0}{1}, $R_\Psi$ and $R_\mathrm{P1}$, we apply a $\pi$ pulse on $f_1$ before and after the RF pulse on the transition.

\subsection{Initialization and readout}

To initialize the register, we start each shot with a repump at 515~nm and then pump at 619~nm on the \kP{1} line and on the \kb{0}{1} line, which leaves the register in \kb{0}{0}. In Fig.~\ref{fig:1}C, because a chirp displaces each line by an amount that depends on its direction, we map each trace onto the line positions of the top trace and scale each line by its height when its own state is prepared. One fit of three Lorentzian lines of non-negative height to the state-prepared traces then gives each population as the share of the prepared line in the summed line heights of its trace; the uncertainties are one standard deviation. In the following experiments in the main text, an optical pulse on the \kb{0}{0} line reads the population of \kb{0}{0}, and an optical pulse on the \kP{1} line reads the population of \kP{1}.

\subsection{The \cthirteen\ zero-field indicator}

A magnetic field can split the \kP{1} doublet, so the gap $D$ can be assigned not only to the dynamic Jahn--Teller effect but also to a residual magnetic field along any direction. Without the constants $A_1$ and $A_2$, the model keeps \kb{1}{0} and \kb{1}{1} degenerate at zero field at any strain. An axial field then separates them linearly, by $\gamma B_z$, so the two $f_2$ lines would cross at $B=0$. A transverse field separates them at second order, by 9.9~kHz/G$^2$ times the square of the field at any azimuth, so a remnant transverse field of about 12~G, which an axial sweep leaves in place, would be needed to open the measured gap.

The strongly coupled \cthirteen\ excludes such a field. With three spins 1/2, the electron, the \sn, and this \cthirteen, every level is doubly degenerate at zero field, and each RF transition is a pair of lines, one for each state of this \cthirteen, that coincide only at $\mathbf{B} = 0$. Along $z$, the two lines of an $f_2$ pair separate by 2.4~MHz/G [Eq.~(\ref{eq:s_doublet})], so their merging in Fig.~\ref{fig:2}D locates the axial zero to within 0.23~G with our linewidths. In the sweep of Fig.~\ref{fig:2}D, the transverse field was set 0.8~G from that of the clock point, a field that would open the doublet by less than 10~kHz. The gap of Fig.~\ref{fig:2}D at $B_z=0$ is therefore not opened by a remnant field. The \cthirteen\ only displaces the avoided crossing of each of its states to $B_z = \mp b/2$, where the two lines approach each other to $D$.

\section{Coherence and spin physics}\label{sec:s_coherence}

\begin{figure}[t]
\centering
\sfig{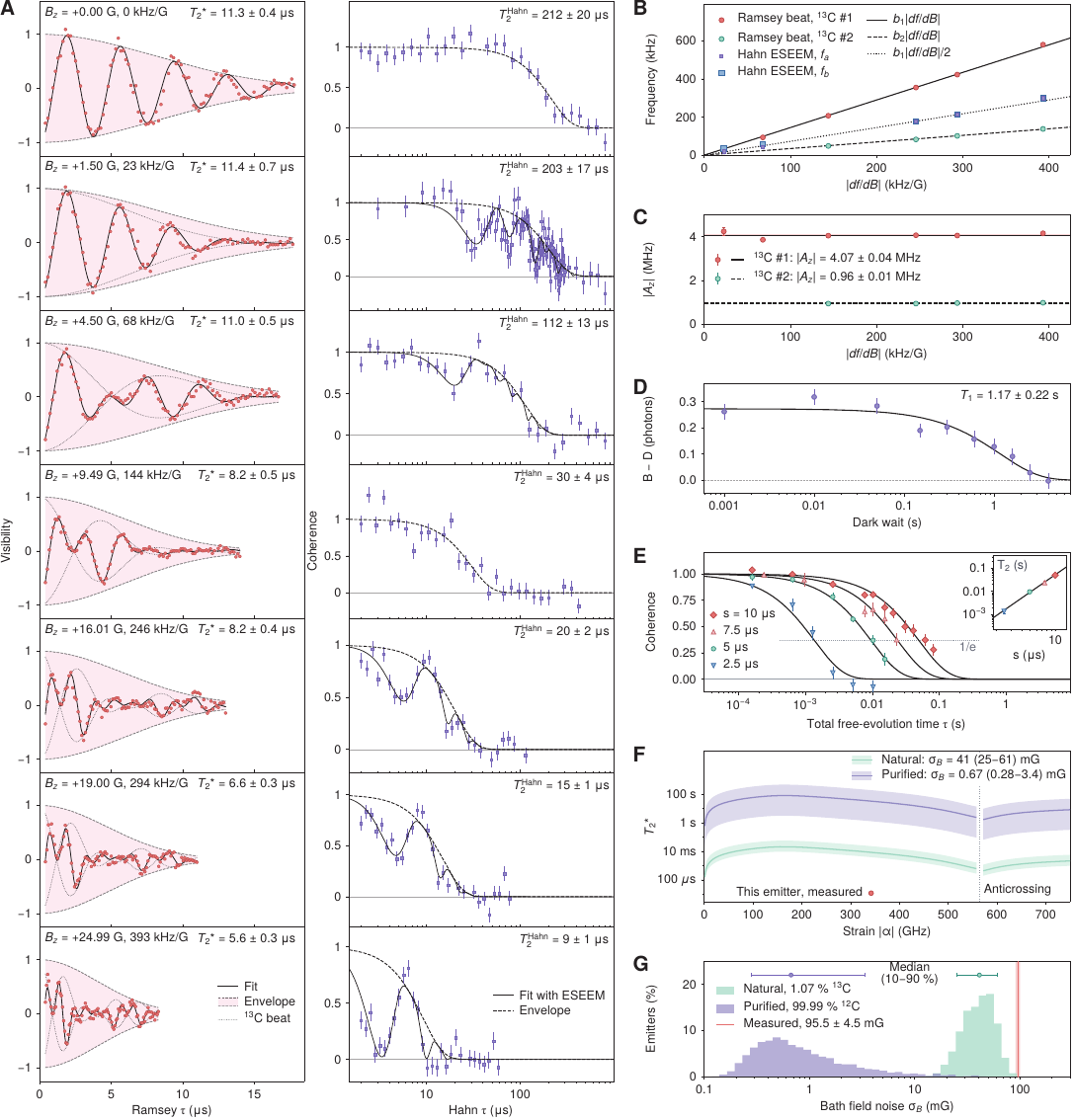}
\caption{\textbf{Coherence experiments and simulations.}
(A)~Ramsey fringes (left) and Hahn echoes (right) at the seven fields $B_z \geq 0$ of Fig.~\ref{fig:3}D. Black lines, fits of Eqs.~(\ref{eq:s_ramsey}) and (\ref{eq:s_eseem}).
(B)~Ramsey beats of \cthirteen~\#1 and \#2 and the frequencies $f_a$ and $f_b$ of the echo fits against \dfdb.
(C)~Couplings $|A_z| = \gamma b$ from the same beats.
(D)~Spin--lattice relaxation ($T_1$) experiment with a fit of $A\exp(-\tau/T_1)$.
(E)~XY16 at fixed spacings $s = 10$\us, 7.5\us, 5\us, and 2.5\us, with fits of $\exp(-\tau/T_2)$; inset, $T_2$ against $s$.
(F)~Field-noise limit of the zero-field $T_2^*$ against the strain $|\alpha|$ for a \snv\ center; circle, this emitter.
(G)~Simulated $\sigma_B$ of 10{,}000 emitters; point with error bar, median and 10th to 90th percentile. Error bars in (A) to (F), one standard deviation.}
\label{fig:s_coherence}
\end{figure}

\subsection{Ramsey and ESEEM fits}

To vary the sensitivity of the memory, we apply 14 axial fields about the three-axis zero with $|B_z|$ up to 25~G and record the Ramsey and the Hahn echo traces at each field (Fig.~\ref{fig:s_coherence}A). We fit $f_1 = F_0 + ad^2 + a_4d^4$ to the Ramsey frequencies, with $d$ the field from the clock point and a separate $F_0$ and field offset for the $B_z < 0$ sweep. The fit gives $a = 7.536 \pm 0.082$~kHz/G$^2$, the curvature $k_z$ of this sweep, and $a_4 = 0.26 \pm 0.16$~Hz/G$^4$, and hence $\dfdb = |2ad + 4a_4d^3|$.

Each unpolarized \cthirteen\ splits the fringe into two equal lines $b_i\dfdb$ apart, so we fit the Ramsey traces by
\begin{equation}
y(\tau) = C + A\,e^{-(\tau/T_2^*)^2}\cos(2\pi f\tau + \phi_\mathrm{R})\cos(\pi b_1\dfdb\,\tau)\cos(\pi b_2\dfdb\,\tau).
\label{eq:s_ramsey}
\end{equation}
A joint fit of the 14 traces gives $b_1 = 1.448 \pm 0.006$~G and $b_2 = 0.346 \pm 0.004$~G. With these held, each trace gives its own $T_2^*$, which is $11.3 \pm 0.4$\us\ at the clock point. We then fit the law of the main text, $T_2^* = [\sqrt{2}\pi(\sigma_{f,0}^2 + \sigma_B^2\dfdb^2)^{1/2}]^{-1}$, to the 14 values as a straight line of $1/T_2^{*2}$ against $\dfdb^2$. The fit gives $\sigma_B = 95.5 \pm 4.5$~mG and $\sigma_{f,0} = 18.9 \pm 0.6$~kHz. At the 2.8~MHz/G that $f_1$ approaches for $\xi \gg 1$, this $\sigma_B$ would give a frequency noise of 270~kHz instead of the $\sigma_Bab_1 \approx 1$~kHz of the clock point, and the law gives a $T_2^*$ that is $14 \pm 1$ times shorter.

We fit the echo by
\begin{align}
C(\tau) &= c + A\,e^{-(\tau/T_2^\mathrm{Hahn})^2}V(\tau), \nonumber\\
V(\tau) &= 1 - 2\sin^2\vartheta\,\sin^2\frac{\pi f_a\tau}{2}\,\sin^2\frac{\pi f_b\tau}{2},
\label{eq:s_eseem}
\end{align}
where $V$ is the electron spin echo envelope modulation (ESEEM) by an unpolarized \cthirteen\ that precesses at $f_a$ and $f_b$ in the two memory qubit states about axes an angle $\vartheta$ apart. We keep $V$ at 11 of the 14 fields. At the clock point, this fit gives $T_2^\mathrm{Hahn} = 212 \pm 20$\us\ with the exponent held at 2, and the longer run of Fig.~\ref{fig:3}F gives $249 \pm 5$\us\ with an exponent of $2.20 \pm 0.14$. The echo extends the coherence 12- to 22-fold near the clock point, where the residual dephasing is quasi-static: from $12.5 \pm 0.4$\us\ to $153 \pm 13$\us\ at 6~kHz/G, from 11.3\us\ to 212\us\ at the clock point, and from 11.5\us\ to 249\us\ in Fig.~\ref{fig:3}, E and F. At 400~kHz/G the gain is only $1.6 \pm 0.2$, from $5.2 \pm 0.3$\us\ to $8.0 \pm 0.9$\us, with the echo fits of Fig.~\ref{fig:3}D, because the dominant noise there, modeled below as precessing at the \cthirteen\ Larmor frequency, varies during the echo.

To describe the echo decay over the whole sweep, we use the filter-function model described in the main text. It gives the decay $e^{-\chi}$, and the $T_2^\mathrm{Hahn}$ line of Fig.~\ref{fig:3}D solves $\chi(T_2^\mathrm{Hahn}) = 1$, with
\begin{equation}
\chi(\tau) = (\tau/T_{2,0})^{p_0} + 8\left(\frac{\sigma_\mathrm{L}\dfdb}{f_\mathrm{L}}\right)^2\sin^4\frac{\pi f_\mathrm{L}\tau}{2} + (2\pi\sigma_\mathrm{OU}\dfdb\,\tau_\mathrm{c})^2\left[\frac{\tau}{\tau_\mathrm{c}} - 3 + 4e^{-\tau/2\tau_\mathrm{c}} - e^{-\tau/\tau_\mathrm{c}}\right].
\label{eq:s_echo}
\end{equation}
The first term is the field-independent decay. The part $\sigma_\mathrm{L}^2 = 0.6\,\sigma_B^2$ of the noise, taken as the precessing share of a dipolar \cthirteen\ field, oscillates at the Larmor frequency $f_\mathrm{L} = \gamma_\mathrm{C}|d|$ ($\gamma_\mathrm{C} = 1.0708$~kHz/G), and the rest, $\sigma_\mathrm{OU}^2 = 0.4\,\sigma_B^2$, is an Ornstein--Uhlenbeck process with an assumed correlation time $\tau_\mathrm{c} = 9.6$~ms~\cite{Hall2014analytic}. These components follow from the dipolar field of a spin bath. In a field along $z$, each \cthirteen\ spin is quantized along $z$, and the $z$ component of its dipolar field at the emitter has two parts. The part from the spin component along $z$ is static during an echo and proportional to $(3\cos^2\zeta - 1)/r^3$, and the part from the transverse spin components precesses at $f_\mathrm{L}$ and is proportional to $3\sin\zeta\cos\zeta/r^3$, where $r$ is the distance of the spin from the emitter and $\zeta$ the angle between the line connecting them and $z$. The average over the directions of this line gives $\langle(3\cos^2\zeta - 1)^2\rangle = 4/5$ for the static part and $\langle 9\sin^2\zeta\cos^2\zeta\rangle = 6/5$ for the precessing one. The static and precessing parts therefore carry two-fifths and three-fifths of $\sigma_B^2$, and their sum is the $\sigma_B^2$ of a spin bath. With $p_0 = 2.20$, the fit to the 14 values of $T_2^\mathrm{Hahn}$ gives an effective $\sigma_B = 156 \pm 19$~mG and $T_2^\mathrm{Hahn} = 192 \pm 27$\us\ at the clock point. This effective $\sigma_B$ exceeds the 95.5~mG of the Ramsey fit because the echo envelopes also contain the modulation of \cthirteen~\#2, which the Ramsey fit separates. The decoherence budget therefore takes $\sigma_B$ from the Ramsey fit.

\subsection{Strongly coupled \cthirteen\ spins}

The Ramsey and Hahn-echo fits see the same two strongly coupled \cthirteen\ spins: \#1, the one discussed in the main text, and the weaker \#2, whose only observed effects are a slower beat of these traces in a field and a splitting of the transitions to \kP{1} by a few hundred~kHz (Secs.~\ref{sec:s_gates} and \ref{sec:s_bell}). A \cthirteen\ that adds $\pm b/2$ to the axial field precesses at $b\dfdb/2$ in each qubit state, so $f_a + f_b$ should equal its Ramsey beat $b\dfdb$ (Fig.~\ref{fig:s_coherence}B). For \cthirteen~\#1, $f_a + f_b$ is 1.00 to 1.06 times the beat above 100~kHz/G. \cthirteen~\#2 modulates the echoes too: a second fitted $V$ at $b\dfdb/2$ gives $b = 0.346 \pm 0.008$~G, which matches the Ramsey $b_2$. The echo fits of Fig.~\ref{fig:s_coherence}A include only \cthirteen~\#1. With $\gamma = \sqrt{2f_1a} = 2.81$~MHz/G, the Ramsey beats give the effective couplings $|A_z| = \gamma b$ of the two spins, $4.07 \pm 0.04$~MHz and $0.96 \pm 0.01$~MHz (Fig.~\ref{fig:s_coherence}C).

\subsection{Dynamical decoupling}

We decouple the memory with XY16~\cite{Gullion1990new}. The sequence applies $N$ $\pi$ pulses on $f_1$ about the axes $+$X, $+$Y, $+$X, $+$Y, $+$Y, $+$X, $+$Y, $+$X, and then their opposites, spaced $s$ apart and $s/2$ from the two $\pi/2$ pulses (Fig.~\ref{fig:3}C). The coherence is the readout contrast, normalized at fixed $N$ to its fitted amplitude and at fixed $s$ to that of a Hahn echo at $\tau = 12$\us\ taken alongside. At fixed $N$, we sweep $\tau$ and fit $\exp[-(\tau/T_2)^p]$. The fit gives $T_2 = 2.23 \pm 0.16$~ms ($p = 2.2 \pm 0.5$) at $N = 64$ and $14.5 \pm 0.9$~ms ($p = 3.3 \pm 1.1$) at $N = 512$. At fixed $s = 17.5$\us\ (Sec.~\ref{sec:s_qram}), we step $N$ from 16 to 22{,}848, so $\tau$ reaches 0.40~s, and fit $A\exp(-\tau/T_2)$ to the eight points of Fig.~\ref{fig:3}G. This gives $A = 0.99$ and $T_2 = 160 \pm 29$~ms, reached after $T_2/s \approx 9{,}200$ pulses (inset). The uncertainty combines in quadrature the fit error (21~ms) and that of the normalization (20~ms).

\subsection{Strain effects on clock transitions}

To see how the coherence changes with strain, we compute the field-noise limit of the clock-point $T_2^*$ against $|\alpha|$ from the calibrated Hamiltonian (Fig.~\ref{fig:s_coherence}F). Near $B = 0$ and without a strongly coupled \cthirteen\ spin, the clock line shifts as $\Delta f_1 = \mathbf{B}^\mathrm{T}\mathsf{K}\,\mathbf{B}$, with $\mathsf{K}$ the curvature tensor at that strain. Quasi-static Gaussian noise $\sigma_B$ on each axis then gives the Ramsey envelope $\prod_i[1 + (4\pi\mu_i\tau)^2]^{-1/4}$, with $\mu_i$ the eigenvalues of $\sigma_B^2\mathsf{K}$, and $T_2^*$ is its $1/e$ time. At the $|\alpha| = 342$~GHz of our emitter, the \cthirteen\ bath simulated below (Fig.~\ref{fig:s_coherence}G) gives a limit of 8.6~ms at natural abundance and 33~s in purified diamond. The limit peaks at $|\alpha| = 164$~GHz, where it is 21~ms at natural abundance and 80~s in purified diamond. At small strain, the clock splitting sets the limit: $f_1$ vanishes at zero strain, so $k_z \approx \gamma^2/2f_1$ diverges. At large strain, \kP{1} approaching \kb{0}{1} sets it, up to their avoided crossing at 565~GHz. 

\subsection{\cthirteen\ bath simulation}

To help understand why our emitter shows a much shorter $T_2^*$ than this predicted field-noise limit, we estimate the \cthirteen\ part of the field noise with a Monte Carlo simulation of 10{,}000 emitters. Every diamond lattice site within 5~nm of the Sn holds a \cthirteen\ with probability 1.07\% (natural abundance) or 0.01\% (purified, 99.99\% $^{12}$C), and farther sites enter as their mean. We leave out \cthirteen\ spins closer than 0.45~nm, which are resolved rather than part of the bath. Of the emitters, 54\% have at least one such spin at natural abundance and 0.7\% in purified diamond. Unpolarized \cthirteen\ spins at distances $r_j$ from the Sn give the rms dipolar field per axis, $\sigma_B^2 = \frac{1}{2}(\mu_0h\gamma_\mathrm{C}/4\pi)^2\sum_jr_j^{-6}$. The 10th, 50th, and 90th percentiles of $\sigma_B$ are 25~mG, 41~mG, and 61~mG (natural) and 0.28~mG, 0.67~mG, and 3.4~mG (purified; Fig.~\ref{fig:s_coherence}G). The measured $\sigma_B = 95.5 \pm 4.5$~mG exceeds the natural range, so we assign the rest to our setup. As a check, the same sum for a nitrogen-vacancy (NV) center without the \mbox{0.45-nm} cut gives $T_2^* = 1.2$\us, against about 1\us\ measured in natural-abundance diamond~\cite{Bauch2018ultralong}.

\subsection{Decoherence budget}\label{sec:s_budget}
We divide the decay rate $1/T_2 = 6.24$~s$^{-1}$ of the XY16 run at $s = 17.5$\us\ (Fig.~\ref{fig:3}G) among four sources. Each multiplies the coherence by its own exponential decay, so their rates add,
\begin{equation}
\frac{1}{T_2} = \Gamma_1 + \Gamma_\mathrm{bath} + \Gamma_\mathrm{setup} + \Gamma_\mathrm{pulse}.
\label{eq:s_budget}
\end{equation}
Spin--lattice relaxation gives $\Gamma_1 = 1/(2T_1) = 0.43$~s$^{-1}$ (Fig.~\ref{fig:s_coherence}D). Magnetic noise reaches the memory mainly through the residual first-order sensitivity of $f_1$ at the clock point, 24.9~kHz/G, 20.5~kHz/G, and 10.9~kHz/G along $x$, $y$, and $z$. This sensitivity comes from \cthirteen~\#1, which adds no noise of its own: at zero field, $f_1$ is the same for both of its states. Its static field, however, moves the saddle point of $f_1$ away from zero field, in opposite directions for its two states, so that a field fluctuation shifts $f_1$ at first order. At the clock point, where the \cthirteen\ spins do not precess, we take the whole field noise on each axis as an Ornstein--Uhlenbeck process of rms $\sigma_B$, with the correlation time $\tau_\mathrm{c} \gg s$ of the Hahn-echo model. Between consecutive pulses, such a field performs a random walk, $\langle[\delta B(t + \Delta t) - \delta B(t)]^2\rangle = 2\sigma_B^2\Delta t/\tau_\mathrm{c}$. The time integral of the sign of the XY16 sequence is a triangle wave of amplitude $s/2$ and mean square $s^2/12$, so the accumulated phase is Gaussian, with a variance that grows linearly in $\tau$. This gives the decay rate
\begin{equation}
\Gamma_B = \frac{(2\pi s)^2}{12\tau_\mathrm{c}}\sum_i\left(\frac{\partial f_1}{\partial B_i}\right)^2\sigma_B^2.
\label{eq:s_xy16}
\end{equation}
With the measured $\sigma_B = 95.5$~mG and an assumed $\tau_\mathrm{c} = 9.6$~ms~\cite{Hall2014analytic}, we get $\Gamma_B = 1.11$~s$^{-1}$. The \cthirteen\ bath, at the median $\sigma_B = 41$~mG of the simulation above, gives $\Gamma_\mathrm{bath} = 0.21$~s$^{-1}$, and the rest of the noise, 86~mG once the bath is subtracted in quadrature, gives $\Gamma_\mathrm{setup} = 0.90$~s$^{-1}$. The remainder, $\Gamma_\mathrm{pulse} = 4.70$~s$^{-1}$, is induced by the decoupling pulses. In the fixed-spacing series of Figs.~\ref{fig:3}G and \ref{fig:s_coherence}E (Table~\ref{tab:s_qram}), the rate left after $\Gamma_1$ and $\Gamma_B$ falls from 740~s$^{-1}$ at $s = 2.5$\us\ to 4.7~s$^{-1}$ at $s = 17.5$\us\ as the pulses are spaced further apart, whereas $\Gamma_1$ does not depend on $s$, and $\Gamma_B$ grows as $s^2$.

Relative to $1/T_2$, the four rates of Eq.~(\ref{eq:s_budget}) are 7\%, 3\%, 14\%, and 75\%. The two magnetic shares are almost entirely due to \cthirteen~\#1: they come from the noise of the bath and of our setup acting through its static field. In an emitter without a strongly coupled \cthirteen\ spin, the first-order sensitivity vanishes, and the same noise, $\sigma_B = 95.5$~mG, enters only at second order, at $9\times10^{-3}$~s$^{-1}$ (Sec.~\ref{sec:s_compare}), less than a hundredth of $\Gamma_B$. With reduced pulse errors, $\Gamma_1$ would then limit the coherence at $2T_1 = 2.3 \pm 0.4$~s.

\section{Quantum gates}\label{sec:s_gates}

\begin{figure}[t]
\centering
\sfig{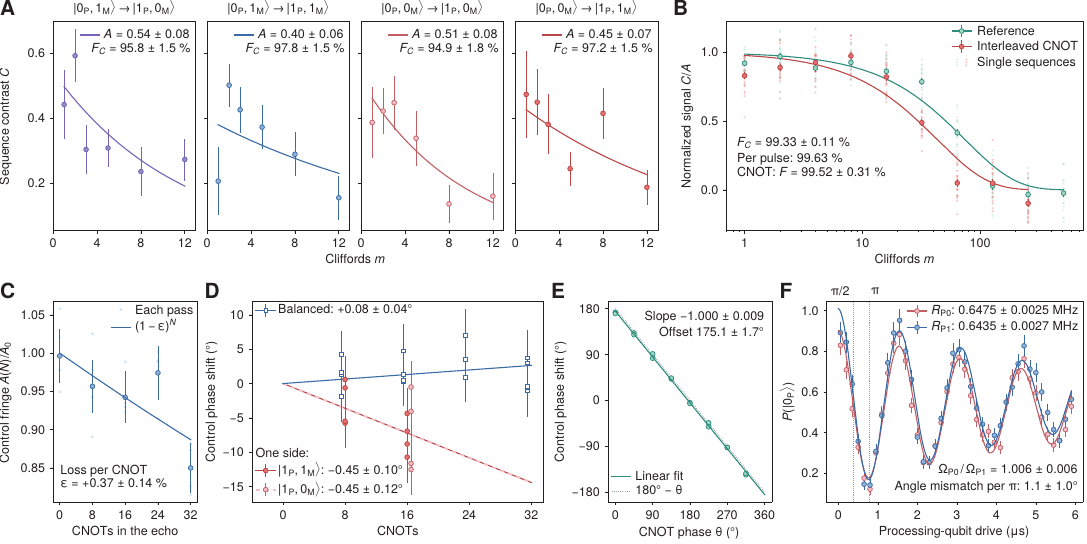}
\caption{\textbf{Randomized benchmarking and gate calibrations.}
(A)~Clifford randomized benchmarking of the four transitions other than the CNOT transition in (B). Points, mean of nine random sequences per length; lines, fits $C = A p^m$.
(B)~Randomized benchmarking of $R_\mathrm{M0}$ and interleaved randomized benchmarking of the CNOT.
(C)~Fringe amplitude with $N$ CNOTs balanced around the echo pulse; line, $(1 - \varepsilon)^N$.
(D)~Phase with all $N$ CNOTs on one side of the echo pulse (control on \kb{1}{1} or \kb{1}{0}) and balanced around it; lines, linear fits.
(E)~Phase kickback against the phase $\theta$ of the second CNOT.
(F)~Rabi oscillations of $R_\mathrm{P0}$ (memory \ket{0}) and $R_\mathrm{P1}$ (memory \ket{1}).
Error bars, standard error of the mean in (A) and (B); one standard deviation in (C) to (F).}
\label{fig:s_gates}
\end{figure}

We drive every gate with an RF magnetic field. In the rotating frame, a resonant pulse of phase $\varphi$ on the transition from \ket{a} up to \ket{b} leaves the other two levels unchanged. Therefore, a $\pi$ pulse takes \ket{a} to $-ie^{i\varphi}\ket{b}$ and \ket{b} to $-ie^{-i\varphi}\ket{a}$, and a $\pi/2$ pulse takes \ket{a} to $(\ket{a} - ie^{i\varphi}\ket{b})/\sqrt{2}$. Therefore, $R_\mathrm{M0}(\pi)$ is the zero-conditioned CNOT gate that flips the memory, times the phase gate $\begin{pmatrix} 1 & 0 \\ 0 & i \end{pmatrix}$ on the processing qubit; $R_\mathrm{P0}(\pi)$ is the same with the qubits exchanged; $R_\mathrm{P1}(\pi)$ is the one-conditioned CNOT that flips the processing qubit, times $\begin{pmatrix} 1 & 0 \\ 0 & -i \end{pmatrix}$ on the memory; $R_\mathrm{P0}+R_\mathrm{P1}(\pi)$ is $X$ on the processing qubit; and $R_\Psi(\pi)$ is the SWAP times a $ZZ$ phase, the inverse of an iSWAP. In our system, the additional phase can be corrected virtually by a change of reference frame.

\subsection{Truth tables}

To correct the truth tables for preparation and readout errors, we measure each with and without the gate. Specifically, we prepare each basis input from \kb{0}{0} by no pulse, $R_\mathrm{M0}(\pi)$, $R_\mathrm{P0}(\pi)$, or $R_\Phi(\pi)$, apply the gate or an idle slot (the same pulse at zero amplitude), and read the four output populations as in Sec.~\ref{sec:s_bell}. We then fit the measured tables $T_\mathrm{id}$ and $T_g$ jointly to
\begin{equation}
T_\mathrm{id} = S, \qquad T_g = G\,S,
\end{equation}
where $S$ (the inputs as prepared and read) and $G$ (the gate) are probability tables. We fit rather than invert, because $T_g T_\mathrm{id}^{-1}$ amplifies the noise of $T_\mathrm{id}$ and has entries outside the range 0 to 1. Figure~\ref{fig:4}C shows $G$, and the mean fidelity is the mean probability of the ideal output in $G$. Without the correction, the means of $T_g$ are 93.3\% (CNOT) and 84.7\% (SWAP). 

\subsection{Randomized benchmarking}

We benchmark all five transitions in their two-level subspaces. In each sequence, we apply $m$ random gates of the single-qubit Clifford group on one transition, each built from $\pm$X/2, $\pm$Y/2, X, and Y, and then a recovery gate to one of its two levels or to the other. We fit the contrast $C$ between the two recoveries with $C = A p^m$. We then insert the CNOT after every random gate, which gives $p_\mathrm{CNOT}$~\cite{Magesan2012efficient}. The fidelities per Clifford and of the CNOT are
\begin{equation}
F_C = 1 - \frac{1 - p}{2}, \qquad F = 1 - \frac{1 - p_\mathrm{CNOT}/p}{2}.
\end{equation}
On the $f_1$ transition (Fig.~\ref{fig:s_gates}B), these give $F_C = 99.33 \pm 0.11\%$ and $F = 99.52 \pm 0.31\%$. Neither decay is a single exponential: the contrast stays nearly constant up to about 16 Cliffords and then falls faster, so these are effective values. Against the elapsed time of the Clifford gates, both decays follow one Gaussian, with $T = 20.2 \pm 0.8$\us\ and $20.9 \pm 1.9$\us, so the CNOT adds no error beyond that of its duration. The other four transitions (Fig.~\ref{fig:s_gates}A) are split by a few hundred~kHz by the second \cthirteen, comparable to their Rabi rates, so their $F_C$ are effective values in this \cthirteen\ environment, not true gate fidelities.

\subsection{CNOT calibrations}

To further calibrate the CNOT, we run three tests with a Ramsey echo of the control (the processing qubit). With $N$ CNOTs balanced around the echo pulse, the fringe falls as $(1 - \varepsilon)^N$ with $\varepsilon = 0.37 \pm 0.14\%$, the coherence the control loses per gate (Fig.~\ref{fig:s_gates}C). With all CNOTs on one side, the phase per CNOT is the same with the control on \kb{1}{1} and on \kb{1}{0} (difference $0.00 \pm 0.16^\circ$), so it is a local rotation that the balanced echo cancels (Fig.~\ref{fig:s_gates}D). A pair of CNOTs, $X(0)$ and $X(\theta)$, moves the control's phase with slope $-1.000 \pm 0.009$, as for a coherent controlled gate (Fig.~\ref{fig:s_gates}E).

\subsection{Unconditional rotation of the processing qubit}

The two-tone pulse $R_\mathrm{P0}+R_\mathrm{P1}(\pi)$ flips the processing qubit whatever the memory holds only if its two transitions have the same Rabi rate, so we calibrate the two drive amplitudes. A different RF amplitude for each of the two transitions matches their Rabi rates (Fig.~\ref{fig:s_gates}F), with $\Omega_\mathrm{P0}/\Omega_\mathrm{P1} = 1.006 \pm 0.006$, a rotation-angle mismatch of $1.1 \pm 1.0^\circ$ per $\pi$ pulse. When the two pulses are combined, our RF power budget limits this single-qubit $\pi$ pulse to 775~ns.

\subsection{Faster gates}
In each transition to one of the doublet states, \kb{1}{0} and \kb{1}{1}, which lie only $\Delta \approx 2.6$~MHz apart (Fig.~\ref{fig:s_clock}E), a pulse resonant with one transition also drives the other, detuned by $\Delta$. A square pulse therefore stays selective only for Rabi rates $\Omega \ll \Delta$, so $\Delta$ rather than the RF power sets the speed of these gates.

One solution is to construct a destructive interference. Specifically, while $R_\Psi$ is driven from \kb{0}{1}, the population of \kb{1}{1} is $[\Omega^2/(\Omega^2+\Delta^2)]\sin^2(\pi\sqrt{\Omega^2+\Delta^2}\,t)$, which returns to zero, with all of it back in \kb{0}{1}, after every full cycle of the off-resonant Rabi frequency $\sqrt{\Omega^2+\Delta^2}$. A $\pi/2$ pulse lasts $1/(4\Omega)$ and a $\pi$ pulse $1/(2\Omega)$, so at $\Omega = \Delta/\sqrt{15}$, where $\sqrt{\Omega^2+\Delta^2} = 4\Omega$, the $\pi/2$ pulse ends after exactly one such cycle and the $\pi$ pulse after two. For $\Delta = 2.6$~MHz, this Rabi rate is $\Omega = 0.67$~MHz. However, because the two transitions share their lower level, the cancellation is exact only if that level stays full. A $\pi/2$ pulse, which half-empties it, still cancels the leak to about 0.15\%, but a $\pi$ pulse, which empties it, keeps a leak of order $[\Omega/(2\Delta)]^2$, about 1.6\% here.

Shaping the pulse gives a more general solution. By varying the amplitude and phase of the drive during the pulse, the neighboring transition can take population and give it back by the end of the pulse, even in a $\pi$ pulse and at Rabi rates above $\Delta$. In this case, the gate time is bounded only by the time needed to resolve two lines $\Delta$ apart. The polarization of the RF field offers a stronger solution, but this is challenging to implement in practice.

\section{On-demand memory access}\label{sec:s_qram}

\begin{figure}[t]
\centering
\includegraphics{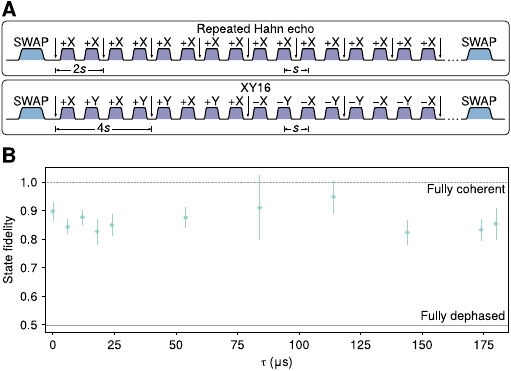}
\caption{\textbf{Decoupling a stored state for fast access.} (A)~The repeated Hahn echo (top) and XY16 (bottom) between two SWAPs. Arrows, where the second SWAP can retrieve the stored quantum state without error. (B)~State fidelity of a state stored under XY16 with $s = 1.5$\us\ and retrieved after every fourth pulse, against the storage time $\tau$. Error bars, one standard deviation.}
\label{fig:s_qram}
\end{figure}

Each node of a quantum random-access memory (QRAM) based on spin--photon interfaces~\cite{Chen2021scalable} must return a stored state whenever asked, at a time not known in advance due to the probabilistic heralded entanglement generation process. We therefore repeat a decoupling sequence with a fixed spacing $s$ between $\pi$ pulses until the state is asked for, so that $\tau = Ns$ grows pulse by pulse (Fig.~\ref{fig:s_qram}). The state can leave the memory through one 467-ns SWAP at the end of any cycle, when the $\pi$ pulses played so far compose to the identity. This occurs every two pulses for a repeated Hahn echo of identical pulses, and every four for XY16, whose phases also cancel pulse errors~\cite{Gullion1990new}. A retrieval thus takes at most one cycle plus one SWAP (Table~\ref{tab:s_qram}).

The spacing sets a trade-off between access speed and coherence time: a short spacing gives fast access, and a long spacing a long coherence (Table~\ref{tab:s_qram}). With XY16 at $s = 1.5$\us, a retrieval takes at most 6.5\us, and states retrieved after every fourth pulse keep a state fidelity of about 0.86 for up to 180\us\ (Fig.~\ref{fig:s_qram}B). This fidelity is close to that of the stored state of Fig.~\ref{fig:4}E, whose XY4 sequence is instead stretched over each storage time. At $s = 17.5$\us, a retrieval takes at most 70.5\us, and $T_2 = 160 \pm 29$~ms (Fig.~\ref{fig:3}G) covers the time for more than 300{,}000 SWAPs.

\begin{table}[t]
\caption{\textbf{Access and coherence of the decoupling sequences.} Access is the longest wait of Fig.~\ref{fig:s_qram} plus one 467-ns SWAP. $T_2$ is from Figs.~\ref{fig:3}G and \ref{fig:s_coherence}E, and SWAPs is $T_2/467$~ns. The series at 2.5 to 10\us\ were taken about 0.8~G from the three-axis zero. The run at 1.5\us\ ends at 180\us. Errors, one standard deviation.}
\label{tab:s_qram}
\centering
\begin{minipage}{\smtabwidth}
\begin{ruledtabular}
\begin{tabular}{ccccc}
 & \multicolumn{2}{c}{Access (\textmu s)} & & \\
$s$ (\textmu s) & Hahn & XY16 & $T_2$ (ms) & SWAPs\\
\hline
1.5 & 3.5 & 6.5 & --- & --- \\
2.5 & 5.5 & 10.5 & $1.35 \pm 0.26$ & $2{,}900 \pm 550$ \\
5 & 10.5 & 20.5 & $9.53 \pm 0.86$ & $20{,}400 \pm 1{,}800$ \\
7.5 & 15.5 & 30.5 & $23.8 \pm 2.8$ & $50{,}900 \pm 5{,}900$ \\
10 & 20.5 & 40.5 & $49.4 \pm 8.6$ & $106{,}000 \pm 18{,}000$ \\
17.5 & 35.5 & 70.5 & $160 \pm 29$ & $343{,}000 \pm 62{,}000$ \\
\end{tabular}
\end{ruledtabular}
\end{minipage}
\end{table}

\section{Bell-state tomography}\label{sec:s_bell}

We bound the Bell-state fidelity by partial tomography, as in Ref.~\cite{Sackett2000experimental}. We write the prepared state by its density matrix $\rho$ and the target Bell state as $(\ket{a}+\ket{b})/\sqrt{2}$, with the Bell pair $(a,b) = (00,11)$ for $\Phi$ and $(01,10)$ for $\Psi$. The target-state fidelity is then the overlap of $\rho$ with this target state,
\begin{equation}
F = \frac{1}{2}\bigl(\langle a| + \langle b|\bigr)\,\rho\,\bigl(\ket{a} + \ket{b}\bigr) = \frac{1}{2}\bigl(\rho_{aa} + \rho_{bb} + \rho_{ab} + \rho_{ba}\bigr) = \frac{P_a + P_b}{2} + \mathrm{Re}\,\rho_{ab},
\label{eq:s_bell_F}
\end{equation}
where $\rho_{jk} = \langle j|\rho|k\rangle$ are the elements of the density matrix, $P_a = \rho_{aa}$ and $P_b = \rho_{bb}$ are the populations of the two basis states, and $\rho_{ab} = \rho_{ba}^*$ is the coherence between them. The fidelity therefore requires the two populations and the coherence of $\rho$.

To read the basis state populations, we bring each to \kb{0}{0} with one $\pi$ pulse (Fig.~\ref{fig:4}F): $R_\mathrm{M0}(\pi)$ for $P_{01}$, $R_\mathrm{P0}(\pi)$ for $P_{10}$, and $R_\Phi(\pi)$ for $P_{11}$. To measure the coherence, we apply the analysis pulse $R_{\Phi/\Psi}(\pi/2,\varphi)$ to the Bell pair. In the basis $\{\ket{a}, \ket{b}\}$, this pulse is the rotation (Sec.~\ref{sec:s_gates})
\begin{equation}
U = \frac{1}{\sqrt{2}}\begin{pmatrix} 1 & -ie^{-i\varphi} \\ -ie^{i\varphi} & 1 \end{pmatrix},
\label{eq:s_bell_U}
\end{equation}
which takes $\rho$ to $U\rho\,U^\dagger$ and leaves in \ket{a} the population
\begin{align}
P(\varphi) = \langle a|U\rho\,U^\dagger|a\rangle &= \frac{1}{2}\bigl(\rho_{aa} + \rho_{bb} + ie^{i\varphi}\rho_{ab} - ie^{-i\varphi}\rho_{ba}\bigr) \nonumber\\
&= \frac{P_a + P_b}{2} + |\rho_{ab}|\cos(\varphi - \varphi_0),
\label{eq:s_bell_fringe}
\end{align}
with $\varphi_0 = -\arg\rho_{ab} - \pi/2$. This produces the fringe of Eq.~(\ref{eq:bell_P}) of the main text, whose amplitude is the magnitude of the coherence. For $\Phi$, \ket{a} is \kb{0}{0}, and we read this population directly; for $\Psi$, \ket{a} is \kb{0}{1}, and a CNOT first brings it to \kb{0}{0}. A fit at eight phases gives the amplitude $a$ of the measured fringe.

We take the target Bell state with the phase of the prepared coherence, so we set $\mathrm{Re}\,\rho_{ab} = |\rho_{ab}|$ in Eq.~(\ref{eq:s_bell_F}). This is valid because the relative phase between \ket{a} and \ket{b} can be changed by a single-qubit phase gate. The fitted amplitude $a$ sets a lower bound on $|\rho_{ab}|$, since an imperfect analysis pulse converts only part of the coherence. Therefore, the target-state fidelity is bounded by
\begin{equation}
F = \frac{P_a + P_b}{2} + |\rho_{ab}| \geq \frac{P_a + P_b}{2} + a.
\label{eq:s_bell_bound}
\end{equation}

The fidelity bounds are limited by the errors of the entangling and analysis pulses and by the decoherence induced by the strongly coupled \cthirteen\ spins. Each of these pulses also drives the neighboring transition $\Delta \approx 2.6$~MHz away, and the second \cthirteen\ splits the transitions to \kP{1} by a few hundred~kHz, comparable to the Rabi rates of the pulses (Sec.~\ref{sec:s_gates}).

\section{Repeater graph state projection}\label{sec:s_rgs}

We estimate the time that this emitter, as a repeater node, needs to emit its photonic graph. The graph has $2m = 28$ arms, $m$ for each link of the node. All $m$ linear-optics Bell measurements on a link fail with probability $2^{-m}$. Over a distance of 50 attenuation lengths, $m = 14$, with loss-tolerant trees of 10 and 5 leaves per level, maximizes the rate per matter qubit~\cite{Hilaire2021resource}.

Each arm of this graph adds a link photon joined to a core photon, which is added to the memory M that starts in \ket{0}. To make an arm, we rotate the processing qubit P with the unconditional RF pulse $R_\mathrm{P0}+R_\mathrm{P1}(\pi/2)$, whose two tones share one phase, and let P emit the link photon. We then rotate P again, apply the CNOT $R_\mathrm{M0}(\pi)$, and let P emit the core photon. Finally, we measure P with a third rotation and a third photon, which records its state, and reset P to \ket{0}. After the last arm, a measurement of M along $Y$ joins the core photons to one another. This sequence adapts the deterministic protocol of Ref.~\cite{Buterakos2017deterministic}, with M as its ancilla and our CNOT in place of its controlled-$Z$ gate. State-vector simulations of four arms confirm that it produces the graph up to single-photon operations.

An arm takes 4.45\us\ and the full graph 125\us\ (Table~\ref{tab:s_arm}), a small fraction of the 160-ms coherence time of M; CNOTs account for only 4\% of this duration. This estimate, for a graph without leaves, is based on the measured durations of the CNOT and of the unconditional rotation of the processing qubit, together with the excited-state lifetime of tin-vacancy centers~\cite{Trusheim2020transform}.

\begin{table}[t]
\caption{\textbf{Time budget of one arm of the graph state.} An emission is two $10\tau_\mathrm{r}$ windows ($\tau_\mathrm{r} = 4.5$~ns~\cite{Trusheim2020transform}) around a flip of P, each opened by a laser $\pi$ pulse from the \ket{1} of the processing qubit. Rotations and flips of P are $R_\mathrm{P0}+R_\mathrm{P1}$ pulses at the measured Rabi rate, 775~ns per $\pi$ pulse.}
\label{tab:s_arm}
\centering
\begin{minipage}{\smtabwidth}
\begin{ruledtabular}
\begin{tabular}{lcccl}
Step & Count & Each & Total & Source\\
\hline
Rotation of P & 3 & 387.5~ns & 1.16\us & measured\\
Emission & 3 & 865~ns & 2.60\us & flip measured\\
CNOT & 1 & 191~ns & 191~ns & measured\\
Reset of P & 1 & 500~ns & 500~ns & assumed\\
\hline
Arm, 2 photons & & & 4.45\us & \\
Graph, 56 photons & & & 125\us & \\
\end{tabular}
\end{ruledtabular}
\end{minipage}
\end{table}

\begin{table}[t]
\caption{\textbf{Every measured point of Fig.~\ref{fig:5}.} The symbol $\approx$ represents a result from a value printed as approximate. (b), built from printed gates; (s), summed from printed parts; (d), derived from a printed coupling. RT, room temperature; QD, quantum dot; TLS, two-level system; HBAR, high-overtone bulk acoustic resonator; e$^-$, electron spin; P1, substitutional nitrogen; PL6, a SiC divacancy; CROT, $\pm\pi/2$ rotation of the memory conditional on the processing qubit; DEER, double electron--electron resonance; CU, $X$ or $Z$ on the memory depending on the processing qubit; CZ, controlled-$Z$; MS, M{\o}lmer--S{\o}rensen.}
\label{tab:s_compare}
\scriptsize
\setlength{\tabcolsep}{2pt}
\begin{ruledtabular}
\begin{tabular}{rllllllr}
Label & Memory & Processing qubit & $T_\mathrm{mem}$ & $t_\mathrm{SWAP}$ & Kind & $N_\mathrm{SWAP}$ & Ref. \\
\colrule
 & \snv\ (this work) & same \snv & 160(29)~ms & 467~ns & iSWAP $R_\Psi(\pi)$ & $3.4\times10^{5}$ & \\
\colrule
1 & NV--\cthirteen & NV e$^-$ & 25(4)~s & 1.26~ms & iSWAP, 2 CROT (b) & $2.0\times10^{4}$ & \cite{Bradley2019ten} \\
2 & NV--\cthirteen, RT & NV e$^-$ & 4.1(5)~ms & 165~ns & SWAP, 3 CNOT (b) & $2.5\times10^{4}$ & \cite{Shim2013room} \\
3 & NV--$^{14}$N & NV e$^-$ & 63(2)~s & 778\us & iSWAP, 2 CROT (b) & $8.1\times10^{4}$ & \cite{Bradley2019ten} \\
4 & NV--P1 & NV e$^-$ & 1.00(4)~ms & 531\us & iSWAP, 2 DEER gates (b) & 1.9 & \cite{Degen2021entanglement} \\
5 & SiV--\cthirteen & SiV e$^-$ & 90(19)~ms & 409\us & iSWAP, 2 CROT (b) & 220 & \cite{Klotz2026bipartite} \\
6 & SiV--$^{29}$Si & SiV e$^-$ & 2.1(1)~s & 29.3\us & SWAP, 3 CNOT (s) & $7.2\times10^{4}$ & \cite{Stas2022robust} \\
\colrule
7 & Er--$^{183}$W & Er e$^-$ & 1.0(2)~s & 143\us & iSWAP, CU + CZ + CU (b) & $7.0\times10^{3}$ & \cite{Xu2026coherent} \\
8 & Er--$^{1}$H & Er e$^-$ & 3.9(2)~ms & 14.5\us & iSWAP, 2 CROT (b) & 270 & \cite{Uysal2023coherent} \\
9 & GaAs QD nuclei & QD e$^-$ & 130(16)\us & 373~ns & iSWAP, 3 exchange pulses (b) & 350 & \cite{Appel2025many} \\
10 & SiC--$^{29}$Si, RT & PL6 e$^-$ & 143(12)\us & 7.3\us & SWAP, 3 CNOT (b) & 20 & \cite{Ren2026decoherence} \\
11 & $^{171}$Yb--$^{51}$V & $^{171}$Yb$^{3+}$ ion & 760(14)\us & 142\us & SWAP, 3 exchange pulses (d) & 5.4 & \cite{Ruskuc2022nuclear} \\
\colrule
12 & $^{9}$Be$^{+}$ & $^{25}$Mg$^{+}$ ion & $\approx$1.5~s & $\approx$70\us & iSWAP, 2 MS phase gates (b) & $2.1\times10^{4}$ & \cite{Tan2015multi} \\
13 & $^{40}$Ca$^{+}$ & $^{40}$Ca$^{+}$ ion & 108(1)~ms & 286\us & iSWAP, 2 MS + mapping (b) & 380 & \cite{Krutyanskiy2023telecom} \\
14 & $^{43}$Ca$^{+}$ & $^{88}$Sr$^{+}$ ion & 14(4)~s & 116\us & iSWAP, 2 CNOT + mapping (b) & $1.2\times10^{5}$ & \cite{Main2026multipartite} \\
15 & $^{171}$Yb$^{+}$ & $^{138}$Ba$^{+}$ ion & $\approx$1.5~s & 400\us & iSWAP, 2 MS (b) & $3.8\times10^{3}$ & \cite{Inlek2017multispecies} \\
\colrule
16 & Al cavity & transmon & 2.044~ms & 424~ns & iSWAP, 3 exchange pulses (b) & $4.8\times10^{3}$ & \cite{Huang2026fast} \\
17 & HBAR phonons & transmon & 806(24)\us & 2.37\us & iSWAP, 3 exchange pulses (d) & 340 & \cite{GarciaBelles2026loss} \\
18 & LiNbO$_3$ phonons & transmon & 1.71(3)\us & 67.3~ns & iSWAP, 3 exchange pulses (d) & 25 & \cite{Wollack2022quantum} \\
19 & Nb cavity & transmon & 34(1)~ms & 2.97\us & iSWAP, 3 exchange pulses (b) & $1.1\times10^{4}$ & \cite{Milul2023superconducting} \\
20 & Si phonons & transmon & 1.02(15)~ms & 3.54\us & iSWAP, 3 exchange pulses (d) & 290 & \cite{Bozkurt2025mechanical} \\
21 & TLS defect & transmon & 0.91(5)\us & 11.5~ns & iSWAP, 1 exchange pulse (d) & 79 & \cite{Chen2024phonon} \\
22 & transmon data qubit & measure qubit & 89\us & 159~ns & iSWAP, 2 CZ (b) & 560 & \cite{GoogleQuantumAI2025quantum} \\
\end{tabular}
\end{ruledtabular}
\end{table}

\section{Platform comparison}\label{sec:s_compare}

The figure of merit $N_\mathrm{SWAP} = T_\mathrm{mem}/t_\mathrm{SWAP}$ is the number of SWAPs that fit in one memory coherence time. Table~\ref{tab:s_compare} lists every measured point of Fig.~\ref{fig:5}.

To compare this register with others, we consider peer-reviewed works and require each point to be one memory qubit next to its processing qubit, where $T_\mathrm{mem}$ is the longest coherence time of the memory that the work demonstrates alongside its gates. $t_\mathrm{SWAP}$ is the duration of one SWAP gate between the two qubits. For the works in this plot, we take the fastest SWAP gate that each work demonstrates. If a work does not mention a SWAP gate duration, we take the minimum time to construct a SWAP gate that the work allows, such as from multiple conditional rotations. In particular, a pulse whose duration is not printed in the work counts as zero, the most favorable choice for that system. As a result, all values used in this comparison come from those printed in the works, as shown in Table~\ref{tab:s_compare}.

We omit neutral-atom arrays from this comparison, many of which lack a division of roles between processing and memory qubits. In the $^{87}$Rb array of Ref.~\cite{Bluvstein2022quantum}, for example, the atoms are all the same kind of qubit, the circuit decides which of them hold data and which serve as ancillas, and they are moved to their gate partners, so the array has no fixed pair of a processing qubit and its memory. Dual-species arrays do divide these roles, with one species holding the data and the other serving as ancillas~\cite{Anand2024dual}. In principle, we could draw either kind with the coherence of the states that store its qubits, such as $1.49 \pm 0.08$~s in Ref.~\cite{Bluvstein2022quantum}. However, in both kinds, the two-qubit gate does not act within these states: it excites the atoms to a Rydberg state that lives for much less than the storage coherence time. Including this decay in $T_\mathrm{mem}$ would require assuming how many gates are applied, which we do not assume for any other platform in this comparison.

For the open star (110~s), we project the current $T_\mathrm{mem}$ assuming perfect pulses and magnetic-field noise only. In particular, we remove the effect of the strongly coupled \cthirteen\ spin, whose quasi-static field sets the residual sensitivity of 11 to 25~kHz/G. The star marks the median, and the 16th to 84th percentile spans 92 to 134~s given the uncertainties of the measured $\sigma_B$ and of the curvatures of $f_1$. This projection represents the field-noise limit on the coherence time of the current emitter and setup. Emitters without a strongly coupled \cthirteen\ spin are common: as noted in Sec.~\ref{sec:s_coherence}, 46\% of the simulated emitters in natural-abundance diamond have no \cthirteen\ spin within 0.45~nm.

\section{Excitation-induced decoherence}\label{sec:s_network}

As a network node, the register must keep its memory coherent while the processing qubit is excited optically many times. An optical pulse on the \kP{1} line excites the register for either state of the memory, and the memory keeps its state through the excitation if the \kP{1} doublet has the same splitting and the same eigenstates in the ground and excited manifolds. In this case, the emitter acquires no memory-dependent phase while it is excited, so there is no decoherence induced by this processing qubit excitation~\cite{Harris2025high}. If the two splittings differ by $\delta\omega$, each excitation leaves a random phase of order $\delta\omega\tau_\mathrm{r}$, with $\tau_\mathrm{r}$ the excited-state lifetime, and after $n$ excitations the memory keeps the fidelity~\cite{Harris2025high}
\begin{equation}
F = \tfrac{1}{2}\bigl[1 + (1 + \delta\omega^2\tau_\mathrm{r}^2)^{-n/2}\bigr].
\end{equation}

The dynamic Jahn--Teller effect splits the doublet differently in the two manifolds. In the ground state, the splitting is $D = 1.36$~MHz, whereas in the excited state the model, with the DFT values of $A_1^e$ and $A_2^e$, gives 0.015~MHz. At zero field, $\delta\omega\tau_\mathrm{r} = 0.04$~rad for $\tau_\mathrm{r} = 4.5$~ns~\cite{Trusheim2020transform}, so the memory should survive about 140 excitations with $F = 95\%$ without any tuning. For comparison, at 1{,}500~G in the $\xi \gg 1$ regime, the nuclear-spin splittings of the two manifolds differ by 430 to 460~MHz, which gives 12 to 13~rad per excitation.

As predicted by our theory model, a small bias field should remove the remaining difference in the $\xi \ll 1$ regime. A transverse field can add to the coupling between \ket{{\Uparrow\uparrow}} and \ket{{\Downarrow\downarrow}} by different amounts in the two manifolds. For our emitter in the main text, a field of about 11~G, nearly normal to the symmetry axis and at an azimuth set by the strain, gives the two doublets the same splitting and the same eigenstates, so that an excitation leaves no phase on the memory. The cancellation is robust: a field error of 0.5~G along any direction still leaves the infidelity per excitation more than ten times below that at zero field, and this infidelity grows as the square of the error. This bias field corresponds to $\xi = 0.03$, so the register stays in the $\xi \ll 1$ regime. The exact field for an emitter depends on its strain and the constants $A_1^g$, $A_1^e$, and $A_2^e$, which require more calibration.

\supplementreferences

\end{document}